\documentclass[aps,pra,reprint,superscriptaddress,amsmath,amssymb,floatfix]{revtex4-2}

\usepackage{graphicx}
\usepackage[dvipsnames]{xcolor}
\usepackage{bm}
\usepackage{dsfont}
\usepackage{amsthm}
\usepackage{mathtools}
\usepackage{booktabs}
\usepackage[colorlinks=true,linkcolor=blue!60!black,citecolor=blue!60!black,urlcolor=blue!60!black]{hyperref}

\theoremstyle{plain}
\newtheorem{theorem}{Theorem}
\newtheorem{proposition}{Proposition}
\newtheorem{lemma}{Lemma}
\newtheorem{corollary}{Corollary}
\theoremstyle{definition}
\newtheorem{definition}{Definition}
\theoremstyle{remark}

\newtheorem{example}{Example}

\DeclareMathOperator{\rank}{rank}
\DeclareMathOperator{\spec}{spec}
\DeclareMathOperator{\diag}{diag}
\DeclareMathOperator{\Frac}{Frac}

\newcommand{\C}{\mathbb{C}}
\newcommand{\R}{\mathbb{R}}
\newcommand{\LUeq}{\sim_{\mathrm{LU}}}
\newcommand{\id}{\mathds{1}}
\newcommand{\ket}[1]{\lvert #1\rangle}
\newcommand{\bra}[1]{\langle #1\rvert}

\newcommand{\X}{\bm{X}}                  
\newcommand{\av}{\bm{a}}                 
\newcommand{\vv}{\bm{v}}                 
\newcommand{\tauv}{\bm{\tau}}            
\newcommand{\Fr}{F}                      
\newcommand{\Phifp}{\bm{\Phi}_{24}}           
\newcommand{\Philmm}{\bm{\Phi}_{16}}          
\newcommand{\Bord}{\mathcal B_{2,d}}     
\newcommand{\Rfull}{\mathcal R_{2,d}}    

\providecommand{\pra}{Phys.\ Rev.\ A}
\providecommand{\prl}{Phys.\ Rev.\ Lett.}

\begin{document}

\title{Local unitary equivalence criteria for generic qubit–qudit mixed states}

\author{Bing Xie}
\email{E-mail: xiebingjiangxi2023@163.com}
\author{Lin Zhang}
\email{Contact author: godyalin@163.com}
\affiliation{School of Mathematical Sciences, Hangzhou Dianzi University, Hangzhou 310018, China}

\date{\today}

\begin{abstract}
Local unitary transformations preserve the correlation properties of quantum states. Studying local unitary (LU) equivalence is therefore important for characterizing quantum correlations. Ordinary marginal-word Bargmann invariants are known not to separate all LU orbits of $2\otimes d$ mixed states, $d\geqslant 3$. We show, however, that a finite family of these invariants suffices to determine LU equivalence for qubit-qudit states with simple marginal spectra and a connected coherence graph. We further prove that the fraction field generated by all polynomial LU invariants coincides with the fraction field generated by the ordinary marginal-word Bargmann invariants; equivalently, each of these two fraction fields is contained in the other. Thus every polynomial LU invariant is a rational expression in ordinary marginal words. We also develop a covariant compression method that, on a suitable domain, reduces the LU equivalence problem to simultaneous unitary similarity with an additional scalar condition. For qubit-qutrit states, this method yields a criterion based on 24 real scalar invariants on specified open sets. For locally maximally mixed qubit-qutrit states, a cubic equivariant vector yields a criterion based on 16 real scalar invariants on a separate open subset. We identify an obstruction arising from continuous rotational symmetries and give examples illustrating the limitations of these criteria.
\end{abstract}

\maketitle

\section{Introduction}\label{sec:intro}

Local unitary (LU) transformations preserve entanglement and other basis-independent correlation properties of bipartite states. Given two states 
$\rho$ and $\sigma$, deciding LU equivalence amounts to asking whether $\sigma=(U\otimes V)\rho(U\otimes V)^\dagger$ for some local unitaries $U$ and $V$. Polynomial invariants provide one approach to this problem~\cite{GrasslRottelerBeth1998,Rains2000polynomial,LindenPopescu1998}. Complete and computable criteria are known for pure multiqubit states~\cite{Kraus2010LU}, whereas mixed-state classification must account for the relations among many more operator degrees of freedom.

Two-qubit mixed states are a well-understood example. Makhlin gave a complete set of 18 polynomial invariants~\cite{Makhlin2002}. Subsequent work reduced the number of invariants in separation criteria~\cite{SunFeiWang2017SciRep} and determined the invariant ring~\cite{KingWelshJarvis2007,XieZhang2026twoqubit}. Another description uses ordinary marginal words~\cite{ZhangXieTao2025framework,ZhangXie2026survey}. These are traces of products built from the state and the two marginals lifted to the joint space. They are invariant under local unitaries and can be estimated by cycle tests without reconstructing the state~\cite{EkertEtAl2002direct,Brun2004,OszmaniecBrodGalvao2024,QuekKaurWilde2024}.

For qubit-qutrit states, ordinary marginal words determine the partial-transpose spectrum and thus decide separability, but they do not separate all LU orbits~\cite{ZhangXie2026insufficient,Peres1996,Horodecki1996}. In particular, even full-rank states with identical ordinary marginal words can be LU inequivalent. For $2\otimes d$ with $d\geqslant3$, these words generate a proper subalgebra of the full LU-invariant ring~\cite{ZhangXie2026insufficient}. A related result holds in $d\otimes d$~\cite{MaShi2026}. General bipartite LU criteria, finite families of permutation invariants, and invariant-ring studies already give several approaches to the separation problem~\cite{Zhou2012LU,Zhou2024multipartite,TurnerMorton2017,Gerdt2011qubitqutrit}. Bargmann-type invariants also give a criterion for completely locally commuting multipartite states with nondegenerate single-party marginals~\cite{ShenChenFei2026CLC}. The questions here are more specific. On which states do ordinary marginal words suffice, and can one construct an explicit criterion for generic qubit-qutrit states with 24 real coordinates, matching the dimension of the generic LU orbit space?

We answer the first question by identifying an open dense domain where ordinary marginal words determine the LU orbit. Equality of the words gives a common conjugator for the state and its lifted marginals. Simple marginal spectra make this conjugator diagonal after aligning the marginal eigenbases. Connectivity of a graph defined by the off-diagonal entries of a diagonal block then forces the diagonal phases to factor into local phases. We also prove that the ordinary marginal-word algebra and the full LU-invariant ring have the same fraction field. Thus every polynomial LU invariant is a rational expression in ordinary marginal words, even when the two polynomial algebras differ.

Our second approach starts from the Pauli decomposition and uses an equivariant vector to construct three compressed operators on the qudit. Under local unitaries, these operators transform by conjugation with the qudit unitary alone. Under the nondegeneracy condition, two states are LU equivalent if and only if their qudit marginals and compressed operators are simultaneously unitarily similar and their equivariant vectors have the same squared norm. When the qubit Bloch vector is used, its squared norm is determined by the compressed operators, which yields a finite polynomial criterion. For qubit-qutrit states satisfying the reconstruction conditions, 24 real invariants determine the compressed tuple once the relative phases of the qutrit marginal eigenvectors are fixed by the same convention.

The qubit Bloch vector vanishes for locally maximally mixed states, so the Bloch-vector construction does not apply. We instead use a cubic equivariant vector to obtain a criterion based on 16 real invariants on an open subset of locally maximally mixed qubit-qutrit states. We also show that certain local symmetries involving continuous qubit rotations prevent any equivariant vector from satisfying the nondegeneracy condition. Finally, we describe how to estimate the compressed trace words using Pauli insertions and cycle tests.

The paper is organized as follows. Section~\ref{sec:prelim} sets up the notation and the trace-word criterion for simultaneous unitary similarity. Sections~\ref{sec:ordinary} and~\ref{sec:compression} develop the two approaches. Sections~\ref{sec:holonomy} and~\ref{sec:lmm} give the 24- and 16-coordinate constructions, respectively. Section~\ref{sec:operational} describes their estimation.

\begin{table*}[t]
	\caption{LU-orbit separation results for mixed states. }
	\label{tab:comparison}
	\begin{ruledtabular}
		\begin{tabular}{llll}
			Ref. & System & Invariants & LU separation \\
			\colrule
			\cite{Makhlin2002} & $2\otimes2$ & 18 polynomials & all states \\
			\cite{SunFeiWang2017SciRep} & $2\otimes2$ & $\leqslant14$ polynomials (case dependent)& all states \\
			\cite{KingWelshJarvis2007,XieZhang2026twoqubit} & $2\otimes2$ & polynomial ring generators & all states \\
			\cite{Zhou2012LU} & $d\otimes d$ & spectral-decomposition traces & all states\footnotemark[1] \\
			\cite{TurnerMorton2017} & finite multipartite & local permutation traces & all states \\
			\cite{ZhangXie2026insufficient} & $2\otimes 3$ & ordinary marginal words & fails for some states \\
			\cite{ZhangXie2026insufficient,MaShi2026} & $d\otimes d~(d\geqslant3)$ & ordinary marginal words & fails for some states \\
			Thm.~\ref{thm:ordinary} & $2\otimes d$ & ordinary marginal words & generic\footnotemark[2] \\
			Thm.~\ref{thm:separator} & $2\otimes d$ & $\bm{\mathcal W}_d$ & generic\footnotemark[2] \\
			Thm.~\ref{thm:fingerprint} & $2\otimes3$ & $\Phifp$ & generic\footnotemark[2] \\
			Thm.~\ref{thm:lmm} & $2\otimes3$ & $\Philmm$ & generic within LMM states
		\end{tabular}
		\footnotetext[1]{Eigenvector phases must be matched even for simple spectra. Degenerate eigenspaces also allow unitary changes of basis.}
		\footnotetext[2]{``Generic” means that each criterion is complete on an open, dense, full-measure subset of the corresponding state space. The subset may depend on the criterion.}
	\end{ruledtabular}
\end{table*}

\section{Preliminaries}\label{sec:prelim}
\subsection{Pauli decomposition}

Every state $\rho_{AB}\in\mathrm D(\C^2\otimes\C^d)$ can be written uniquely as
\begin{equation}\label{eq:pauli}
  \rho_{AB}=\frac12\Big(\id\otimes \rho_B+\sum_{i=1}^{3}\sigma_i\otimes X_i\Big),  
\end{equation}
where $\sigma_i$ are the Pauli matrices, $\rho_B=\operatorname{Tr}_A[\rho_{AB}]$, and $X_i=\operatorname{Tr}_A[(\sigma_i\otimes\id)\rho_{AB}]$ are $d\times d$ Hermitian matrices. We write $\X=(X_1,X_2,X_3)^T$. 

For $U\in\mathrm{SU}(2)$, let $R\in\mathrm{SO}(3)$ be the
rotation induced by conjugation with $U$, defined by $U\sigma_jU^\dagger=\sum_iR_{ij}\sigma_i$. Then a local unitary transformation $U\otimes V$, with $V\in \mathrm{U}(d)$, acts as
\begin{equation}\label{eq:action}
  \rho_B\mapsto V\rho_B V^\dagger,  \qquad  \X\mapsto R\,(V\X V^\dagger).  
\end{equation}
Here $V\bm X V^\dagger$ denotes componentwise conjugation,
that is, $(V\bm X V^\dagger)_i=VX_iV^\dagger$ for $i=1,2,3$. In components, $\bigl[R(V\X V^\dagger)\bigr]_i=\sum_{j=1}^3 R_{ij}VX_jV^\dagger$ for $i=1,2,3$.

Since the overall phase of $V\in \mathrm{U}(d)$ acts trivially by conjugation, the effective local action on the qudit side is $\mathrm{PU}(d)=\mathrm{U}(d)/\mathrm{U}(1)\). Therefore, two states are LU equivalent if and only if their corresponding tuples $(\rho_B,\X)$ lie in the same orbit of the $\mathrm{SO}(3)\times \mathrm{PU}(d)$ action. 
The decomposition~\eqref{eq:pauli} is the standard Bloch-type representation used, e.g., in Refs.~\cite{Makhlin2002,Jing2015generic}. 

Two families of scalar data will appear repeatedly: the Bloch vector of the qubit marginal and the Gram matrix of the correlation operators,
\begin{equation}\label{eq:aG}
  a_i=\operatorname{Tr} (X_i),  \qquad  G_{ij}=\operatorname{Tr}(X_iX_j).
 \end{equation}
Indeed $\rho_A=\frac12(\id+\av\cdot\bm{\sigma})$, and $G$ is real symmetric and positive semidefinite.
By Eq.~\eqref{eq:action}, $\av\mapsto R\av$ and $G\mapsto RGR^T$.

\subsection{Ordinary marginal-word Bargmann invariants}\label{sec:marginal}

In Ref.~\cite{ZhangXie2026insufficient}, an ordinary marginal-word Bargmann invariant (abbr. ordinary marginal-word) $B_w$ of a quantum state $\rho_{AB}$ is built from the three operators
$$
Y_0(\rho)=\rho,\qquad
Y_1(\rho)=\rho_A\otimes\id,\qquad
Y_2(\rho)=\id\otimes\rho_B.
$$
Define the associated canonical triple $\bm{Y}(\rho):=\bigl(Y_0(\rho),Y_1(\rho),Y_2(\rho)\bigr)$. For a word $w=i_1\cdots i_k$ in the alphabet
$\{0,1,2\}$, the corresponding ordinary marginal-word is
$$
B_w(\rho):=\operatorname{Tr}\bigl(Y_{i_1}(\rho)\cdots Y_{i_k}(\rho)\bigr).
$$
For example, $B_{01}(\rho)=\operatorname{Tr}(\rho^2_A)$.

Each $B_w$ is invariant under local unitaries, since the three matrices
$Y_0,Y_1,Y_2$ are simultaneously conjugated by the same local unitary.
We write $\mathcal B_{2,d}$ for the complex algebra generated by all
marginal words $B_w$, and $\mathcal R_{2,d}$ for the algebra of all
polynomial LU invariants of trace-one Hermitian operators on
$\mathbb C^2\otimes\mathbb C^d$.

Ref.~\cite{ZhangXie2026insufficient} shows that
$$
\mathcal B_{2,d}=\mathcal R_{2,d}
$$
only for $d=2$. For $d\geqslant3$, the marginal-word algebra is a proper
subalgebra of the full LU-invariant ring.

\subsection{Simultaneous unitary similarity}
\label{sec:sus}
The ordinary marginal words introduced above and the compressed invariants considered later both lead to simultaneous unitary similarity problems for tuples of matrices. We therefore recall two standard results that will be used.

Let $\bm{A}=(A_1,\dots,A_m)$ be an $m$-tuple of $n\times n$ matrices. For a word $ w=j_1\cdots j_k $ in the alphabet $\{1,\dots,m\}$, we write
$$
w(\bm{A}):=A_{j_1}\cdots A_{j_k}, \qquad \operatorname{Tr} [w(\bm{A})]:=\operatorname{Tr}(A_{j_1}\cdots A_{j_k}), 
$$
and call $\operatorname{Tr} [w(\bm{A})]$ a trace word. The integer $|w|=k$ denotes the length of $w$.

\begin{lemma}[\cite{FutornyHornSergeichuk2017}]
	\label{lem:specht}
	Let $\bm{A}=(A_1,\dots,A_m)$ and $\bm{A}'=(A'_1,\dots,A'_m)$ be two $m$-tuples of
	$n\times n$ Hermitian matrices. Then $\operatorname{Tr} [w(\bm{A})]=\operatorname{Tr} [w(\bm{A}')]$ for every word
	$w$ if and only if there is a common $V\in \mathrm{U}(n)$ such that
	$A'_j=VA_jV^\dagger$ for all $j=1,\dots,m$.
\end{lemma}

This is the multivariate form of Specht's criterion \cite{Specht1940,Wiegmann1961}, stated in this form in Ref.~\cite{FutornyHornSergeichuk2017}. For Hermitian tuples, words in the adjoints $A_j^\dagger$ are redundant.

The algebra of polynomial invariants of $m$-tuples of $n\times n$ matrices under simultaneous conjugation consists of all polynomial functions $f(A_1,\dots,A_m)$ in the matrix entries satisfying
$$
f(SA_1S^{-1},\dots,SA_mS^{-1})=f(A_1,\dots,A_m)
$$
for every $S\in \mathrm{GL}_n(\mathbb C)$.

\begin{lemma}[\cite{Formanek1991CBMS,Procesi1976,Razmyslov1974,Drensky2005computing}]
	\label{lem:lengthbound}
	Let $N(n)$ be the class of nilpotency in the Nagata--Higman theorem. Then the algebra of polynomial invariants of $m$-tuples $\bm{X}=(X_1,\ldots,X_m)$ of $n\times n$ matrices under simultaneous conjugation by $\mathrm{GL}_n$ is generated by the trace words
	$$
	\operatorname{Tr}(X_{i_1}\cdots X_{i_k}),
	\qquad 1\leqslant k\leqslant N(n).
	$$
\end{lemma}
Here $N(n)$ denotes the smallest integer $N$ such that, whenever an associative algebra without identity over a field of characteristic zero satisfies $x^n=0$ for every element $x$, the product of any $N$ elements vanishes \cite{DubnovIvanov1943,Formanek1991CBMS,Drensky2005computing}. It satisfies $ \frac{n(n+1)}2\leqslant N(n)\leqslant n^2$ \cite{Kuzmin1975,Razmyslov1974}, with $ N(2)=3, N(3)=6$ \cite{Dubnov1935,Drensky2005computing}, and $N(4)=10$ \cite{VaughanLee1993}.

By Lemma~\ref{lem:lengthbound}, traces of words of length at most $N(n)$ generate the trace algebra. Thus agreement on these traces implies agreement on traces of all words. Lemma~\ref{lem:specht} then gives simultaneous unitary similarity.

\begin{corollary}
	\label{cor:sus-length}
	Let $\bm{A}=(A_1,\ldots,A_m)$ and $\bm{A}'=(A'_1,\ldots,A'_m)$ be two $m$-tuples of $n\times n$ Hermitian matrices. Then there exists a common $V\in \mathrm{U}(n)$ such that $A'_j=VA_jV^\dagger$ for all $j$ if and only if
	$$
	\operatorname{Tr} [w(\bm{A})]=\operatorname{Tr} [w(\bm{A}')]
	$$
	for every word $w$ of length $|w|\leqslant N(n)$.
\end{corollary}

\section{Ordinary marginal words and LU equivalence}
\label{sec:ordinary}

\subsection{Distinguishing Local Unitary Orbits Using Ordinary Marginal Words}

By Lemma~\ref{lem:specht}, $B_w(\sigma)=B_w(\rho)$ for every word if and only if the two Hermitian triples $\bm{Y}(\rho)$ and $\bm{Y}(\sigma)$ are simultaneously unitarily similar, i.e., there exists a common $W\in \mathrm{U}(2d)$ with
\begin{equation}
  W\,Y_i(\rho)\,W^\dagger=Y_i(\sigma),
  \qquad i=0,1,2.
  \label{eq:global}
\end{equation}
The states $\rho$ and $\sigma$ are LU equivalent if there exist unitaries $U$ and $V$ such that Eq.~\eqref{eq:global} holds with $W=U\otimes V$. The question is under what conditions a unitary $W$ satisfying Eq.~\eqref{eq:global} must be a product unitary.

Suppose that $\rho_A$ and $\rho_B$ have simple spectra.
Let $\ket0,\ket1$ be eigenvectors of $\rho_A$, with $\ket0$ belonging to the larger eigenvalue, and let $\ket1,\dots,\ket d$ be eigenvectors of $\rho_B$ ordered by decreasing eigenvalue. We write $\ket{a,j}=\ket a\otimes\ket j$ and decompose
\begin{equation}
  \rho=\sum_{a,b=0}^{1}\ket a\bra b\otimes R_{ab}.
  \label{eq:blocks}
\end{equation}

The \emph{coherence graph} $\Gamma_\rho$ has the vertices $1,\dots,d$ and an edge $\{j,k\}$ whenever $(R_{00})_{jk}\neq0$ and $j\neq k$.
Since $\rho_B=R_{00}+R_{11}$ is diagonal, $(R_{11})_{jk}=-(R_{00})_{jk}$ for $j\ne k$, so the qubit label plays no role, and the phases of the eigenvectors do not affect which entries vanish. With spectral projectors $P_0=\ket{0}\bra{0}$ of $\rho_A$ and $Q_j=\ket{j}\bra{j}$ of $\rho_B$, the edge weights are
\begin{equation}
  \omega_{jk}=\operatorname{Tr}\big[(P_0\otimes Q_j)\,\rho\,(P_0\otimes Q_k)\,\rho\big]=\big|(R_{00})_{jk}\big|^2.
  \label{eq:omega}
\end{equation}
The quantities $\omega_{jk}$ are LU invariants. Consequently $\Gamma_\rho$ is precisely the graph formed by the nonzero edge weights $\omega_{jk}$.

\begin{theorem}
\label{thm:ordinary}
Let $\rho\in\mathrm D(\C^2\otimes\C^d)$ have marginals with simple spectra and a connected coherence graph $\Gamma_\rho$.
Then $\sigma\LUeq\rho$ if and only if $B_w(\sigma)=B_w(\rho)$ for every word $w$.
\end{theorem}

\begin{proof}
Necessity is clear. For sufficiency, suppose that $B_w(\sigma)=B_w(\rho)$ for every word $w$. The words $Y_1^k$ and $Y_2^k$ determine $\operatorname{Tr}(\rho_A^k)$ and $\operatorname{Tr}(\rho_B^k)$, since $\operatorname{Tr}(Y_1^k)=d\,\operatorname{Tr}(\rho_A^k)$ and $\operatorname{Tr}(Y_2^k)=2\,\operatorname{Tr}(\rho_B^k)$. Therefore, $\sigma$ has the same marginal spectra. There must exist local unitaries $U_A$ and $U_B$ such that
$$
U_A\sigma_AU_A^\dagger=\rho_A,\qquad U_B\sigma_BU_B^\dagger=\rho_B.
$$

Define $\widetilde{\sigma}
=(U_A\otimes U_B)\sigma(U_A\otimes U_B)^\dagger$.
Then $\widetilde{\sigma}\LUeq\sigma$ and $\widetilde{\sigma}_A=\rho_A,~ \widetilde{\sigma}_B=\rho_B$. Since $\sigma\LUeq\widetilde{\sigma}$, it suffices to prove that $\widetilde{\sigma}\LUeq\rho$. By Eq.~\eqref{eq:global}, after replacing the original unitary by $\widetilde W=(U_A\otimes U_B)W$, we have
$$
\widetilde W Y_i(\rho)\widetilde W^\dagger=Y_i(\widetilde{\sigma}),\qquad i=0,1,2.
$$
In particular,
$$
\widetilde W(\rho_A\otimes\id)\widetilde W^\dagger
=\rho_A\otimes\id,
\qquad
\widetilde W(\id\otimes\rho_B)\widetilde W^\dagger
=\id\otimes\rho_B.
$$
Thus $\widetilde W$ commutes with both $\rho_A\otimes\id$ and $\id\otimes\rho_B$. Since the marginal spectra are simple, their joint eigenspaces are the one-dimensional spaces $\C\ket{a,j}$, and therefore
$$
\widetilde W\ket{a,j}=e^{i\theta_{aj}}\ket{a,j}.
$$

For $j\neq k$, the off-diagonal entries of $\widetilde{\sigma}_B=\rho_B$ vanish. Since $
\widetilde{\sigma}=\widetilde W\rho\,\widetilde W^\dagger$ and $\widetilde W\ket{a,j}=e^{i\theta_{aj}}\ket{a,j}$,
the $(j,k)$ entry of $\widetilde{\sigma}_B$ is
$$
e^{i(\theta_{0j}-\theta_{0k})}(R_{00})_{jk}
+
e^{i(\theta_{1j}-\theta_{1k})}(R_{11})_{jk}.
$$
Hence $
e^{i(\theta_{0j}-\theta_{0k})}(R_{00})_{jk}
+
e^{i(\theta_{1j}-\theta_{1k})}(R_{11})_{jk}=0$.
Using $(R_{11})_{jk}=-(R_{00})_{jk}$, we find that whenever $\{j,k\}$ is an edge of $\Gamma_\rho$, so that $(R_{00})_{jk}\neq0$,
$$
e^{i(\theta_{0j}-\theta_{0k})}=e^{i(\theta_{1j}-\theta_{1k})}.
$$
Equivalently, if $\phi_j:=\theta_{1j}-\theta_{0j}$,
then $\phi_j=\phi_k \pmod{2\pi}$ for every edge $\{j,k\}$ of the coherence graph $\Gamma_\rho$. 

Since $\Gamma_\rho$ is connected, $e^{i\phi_j}=e^{i\phi}$ for all $j$, where $\phi=\phi_1$. Therefore
$$
\widetilde W=\diag(1,e^{i\phi})\otimes\diag(e^{i\theta_{01}},\dots,e^{i\theta_{0d}}),
$$
so $\widetilde W$ is a local unitary. Hence
$\widetilde{\sigma}\LUeq\rho$. Since $\widetilde{\sigma}\LUeq\sigma$, it follows that
$\sigma\LUeq\rho$.
\end{proof}

This implication is special to the qubit case. If the first subsystem has dimension $m\geqslant3$, then $\rho_B=\sum_{a=1}^m R_{aa}$, and for each $j\ne k$ one obtains only $\sum_a(R_{aa})_{jk}=0$ and $\sum_a u_a(R_{aa})_{jk}=0$, where $u_a$ are the relevant phase ratios. These two relations are generally insufficient to force all $m$ phase ratios $u_a$ to coincide. Thus the phase-locking argument used above does not extend directly beyond qubits. This is another manifestation, on the side of ordinary invariants, of the special low-dimensional structure of qubits exploited in Sec.~\ref{sec:compression}.

By Corollary~\ref{cor:sus-length}, the values of trace words of length at most $N(2d)$ determine those of all trace words. Together with Theorem~\ref{thm:ordinary}, this yields the following finite criterion for LU equivalence.

\begin{corollary}\label{cor:ordinary-finite}
For $\rho$ as in Theorem~\ref{thm:ordinary}, $\sigma\LUeq\rho$ if and only if $B_w(\sigma)=B_w(\rho)$ for all words of length $|w|\leqslant N(2d)\leqslant4d^2$.
\end{corollary}

The following proposition establishes that the hypotheses of
Theorem~\ref{thm:ordinary} hold generically.


\begin{proposition}\label{prop:ordinary-generic}
The states with simple marginal spectra and connected coherence graph form an open dense subset of full measure in
$\mathrm D(\mathbb C^2\otimes\mathbb C^d)$.
\end{proposition}

This proposition shows that ordinary marginal words completely determine the LU equivalence class of almost every $2\otimes d$ quantum state,
although they need not separate all LU orbits.

\subsection{Expressing LU invariants through ordinary marginal words}
The preceding subsection shows that ordinary marginal words determine the LU equivalence class of almost every state. We now ask whether other polynomial LU invariants can be expressed in terms of these words. $\Bord$ consists of polynomial expressions in ordinary marginal words, whereas $\Rfull$ contains all polynomial LU invariants. For $d\geqslant3$ these algebras are different, with $\mathcal B_{2,d}\subsetneq\mathcal R_{2,d}$, so polynomial expressions alone do not suffice \cite{ZhangXie2026insufficient}. Nevertheless, we show that every polynomial LU invariant can be expressed as a quotient of two polynomials in ordinary marginal words, with a denominator that is not identically zero.

\begin{theorem}\label{thm:birational}
For every $d\geqslant2$, it holds that
$$\Frac\Bord=\Frac\Rfull,$$
where, for either $\mathcal S=\Bord$ or $\mathcal S=\Rfull$, $\Frac\mathcal S
=\{p/q:p,q\in\mathcal S,\ q\ne0\}$ denotes the fraction field of $\mathcal S$.
\end{theorem}

The proof is given in Appendix B. The following corollary provides a common denominator: there exists a fixed nonzero $D\in\mathcal B_{2,d}$ such that every polynomial LU invariant can be written as $p/D^k$, where $p\in\mathcal B_{2,d}$ and the integer $k\geqslant0$ may depend on the invariant. Thus all polynomial LU invariants can be recovered from ordinary marginal words wherever $D\neq0$.

To state this precisely, for either algebra $\mathcal S=\mathcal B_{2,d}$ or $\mathcal S=\mathcal R_{2,d}$, write
$$
\mathcal S[D^{-1}]
=\{p/D^k:p\in\mathcal S,\ k\geqslant0\}.
$$
This algebra allows division by powers of $D$ and is called the localization of $\mathcal S$ at $D$.

\begin{corollary}
\label{cor:localization}
For every $d\geqslant2$, there exists a nonzero
$D\in\Bord$ such that
$$
\Bord[D^{-1}]=\Rfull[D^{-1}].
$$
For any such $D$, if two states $\rho$ and
$\sigma$ have identical ordinary marginal words
but are not LU equivalent, then
$D(\rho)=D(\sigma)=0$.
Moreover, for $d\geqslant3$, $D$ vanishes on all
LMM states.
\end{corollary}


\section{Criteria for Local Unitary Equivalence via Covariant Compression}\label{sec:compression}

\subsection{Compressed operators and their transformation properties}
We formulate the construction for a general equivariant map so that it applies both to the Bloch vector $\bm{a}$ and to the cubic vector $\bm{\tau}$ introduced later for LMM states.

Let $\bm{v}:\mathcal D(\mathbb C^2\otimes\mathbb C^d)
\longrightarrow\mathbb R^3$ be an \emph{equivariant map}, meaning that
$$
\bm{v}\!\left((U\otimes V)\rho(U\otimes V)^\dagger\right)
=R_U\bm{v}(\rho),
$$
where $R_U\in\mathrm{SO}(3)$ is the rotation induced by the qubit unitary $U$. 

\begin{definition}
For such a map $\bm{v}$ and $\rho$ in Eq. \eqref{eq:pauli}, let $\Fr_{\vv}=\big[\,\vv,\ G\vv,\ \vv\times G\vv\,\big]$, where $G_{ij}=\operatorname{Tr}(X_iX_j)$. Define the associated \emph{compressed operators} by
\begin{equation}
  C_j=\sum_{i=1}^{3}(\Fr_{\vv})_{ij}\,X_i,
  \label{eq:Cr}
\end{equation}
with $j=1,2,3$,
and we set $s_{\vv}:=\|\vv\|^2$ and $\Delta_{\vv}:=\|\vv\times G\vv\|^2$.
\end{definition}

Writing $\bm{C}:=(C_1,C_2,C_3)^T$,
the three operator definitions can be expressed compactly as
$$
\bm{C}=F_{\bm{v}}^{T}\bm{X}.
$$
The following lemma shows that the qubit rotation cancels in $F_{\bm v}^{T}\bm X$, while the qudit unitary acts by simultaneous conjugation.

\begin{lemma}	\label{lem:covariance}
Let $\rho'=(U\otimes V)\rho(U\otimes V)^\dagger.$ For a fixed equivariant map $\bm{v}$, let $C_j$ and $C_j'$ denote the compressed operators constructed from $\rho$ and $\rho'$, respectively. Then $	C_j'=VC_jV^\dagger$, $j=1,2,3.$
\end{lemma}

\begin{proof}
	Since $\vv\mapsto R\vv$ and $G\mapsto RGR^T$, the three columns of $\Fr_{\vv}$ transform as $\Fr_{\vv}\mapsto R\Fr_{\vv}$. For the third column this uses $R\bm{x}\times R\bm{y}=\det(R)\,R(\bm{x}\times\bm{y})$ with $\det R=1$. Hence, using $R^TR=\id_3$,
\begin{eqnarray*}
C_r'	&=&\sum_{i,j}(RF_{\bm{v}})_{ir}R_{ij}\,VX_jV^\dagger\\
	&=&\sum_j(F_{\bm{v}})_{jr}\,VX_jV^\dagger\\
	&=&VC_rV^\dagger.
\end{eqnarray*}
\end{proof}

The Bloch vector $\bm{a}$ of the qubit marginal transforms as $\bm{a}\mapsto R\bm{a}$ under local unitary transformations. Hence it satisfies the equivariance condition, and we may choose $\bm{v}=\bm{a}$. It gives
\begin{equation}
  \begin{gathered}
  C_1=\sum_ia_iX_i,\qquad C_2=\sum_i(G\av)_iX_i,\\
  C_3=\sum_i(\av\times G\av)_iX_i,
  \end{gathered}
  \label{eq:Cr-bloch}
\end{equation}
which are homogeneous polynomials of degrees $2$, $4$, and $5$ in the entries of $\rho$.

Related constructions using Bloch vectors and correlation matrices have been employed to construct polynomial LU invariants for multiqubit states~\cite{Jing2015generic,SunFeiWang2017SciRep}.
In the present construction, the compressed operators satisfy $C_j'=VC_jV^\dagger$, so their transformation law no longer involves the qubit rotation.
The remaining simultaneous conjugation by $V\in \mathrm{U}(d)$ is then treated using matrix invariant theory.

\subsection{Reduction to simultaneous unitary similarity}

We next show that, when $\Delta_{\vv}>0$, the operators $\rho_B,C_1,C_2,C_3$, together with the scalar $s_{\vv}$, provide a complete criterion for LU equivalence.

With $\alpha=\vv^T\vv$, $\beta=\vv^TG\vv$, and $\gamma=\vv^TG^2\vv$, the identities $\vv\cdot(\vv\times G\vv)=G\vv\cdot(\vv\times G\vv)=0$ and Lagrange's identity give
\begin{equation}
  \Fr_{\vv}^T\Fr_{\vv}=
  \begin{pmatrix}\alpha&\beta&0\\\beta&\gamma&0\\0&0&\alpha\gamma-\beta^2\end{pmatrix},~~~
  \Delta_{\vv}=\alpha\gamma-\beta^2.
  \label{eq:FtF}
\end{equation}
Moreover, these scalars satisfy $\alpha=s_{\bm{v}},\beta=\operatorname{Tr}(C_1^2)$, and $\gamma=\operatorname{Tr}(C_1C_2)$. For the choice $\bm{v}=\bm{a}$, we also have $\alpha=\operatorname{Tr}(C_1)$.

Thus, simultaneous unitary similarity of the compressed tuples
and equality of $s_{\bm v}$ imply equality of the Gram matrices
$F_{\bm v}^{T}F_{\bm v}$ for the two states.

\begin{theorem}
\label{thm:compression}
Let $\vv$ be an equivariant map and let $\rho,\sigma\in\mathrm D(\C^2\otimes\C^d)$ with $\Delta_{\vv}(\rho)>0$.
Then $\rho\LUeq\sigma$ if and only if $s_{\vv}(\rho)=s_{\vv}(\sigma)$ and there is $V\in \mathrm{U}(d)$ with
\begin{equation}\label{eq:simsim}
  \sigma_B=V\rho_B V^\dagger,  \qquad  C_r(\sigma)=VC_r(\rho)V^\dagger  
\end{equation}
for $r=1,2,3$. For the Bloch map $\vv=\av$ the condition on $s_{\vv}$ is implied by Eq.~\eqref{eq:simsim}.
\end{theorem}

\begin{proof}
Suppose that $\rho\sim_{\mathrm{LU}}\sigma$. Then there exist $U\in\mathrm{U}(2)$ and $V\in\mathrm{U}(d)$ such that $\sigma=(U\otimes V)\rho(U\otimes V)^\dagger\). By equivariance, \(\bm{v}(\sigma)=R_U\bm{v}(\rho)\). Since \(R_U\) is orthogonal, \(s_{\bm{v}}(\sigma)=\|\bm{v}(\sigma)\|^2=\|\bm{v}(\rho)\|^2=s_{\bm{v}}(\rho)\). Taking the partial trace over the qubit gives \(\sigma_B=V\rho_B V^\dagger\). Moreover, the covariance lemma gives \(C_r(\sigma)=VC_r(\rho)V^\dagger\) for \(r=1,2,3\), with the same unitary \(V\). Thus all the required conditions hold.

Conversely, Eq.~\eqref{eq:simsim} and $s_{\vv}(\rho)=s_{\vv}(\sigma)$ give equal values of $\alpha,\beta,\gamma$, hence $\Fr_\sigma^T\Fr_\sigma=\Fr_\rho^T\Fr_\rho$ by Eq.~\eqref{eq:FtF}, where $\Fr_\rho:=\Fr_{\vv}(\rho)$.
Since $\det\Fr_\rho=\Delta_{\vv}(\rho)>0$, the matrix $R=\Fr_\sigma\Fr_\rho^{-1}$ satisfies $R^TR=\id$ and $$\det R=\frac{\det\Fr_\sigma}{\det\Fr_\rho}=1,$$ 
so $R\in \mathrm{SO}(3)$.
Since $\bm{C}=\Fr_{\vv}^T\X$, Eq.~\eqref{eq:simsim} reads 
$$
\Fr^T_\sigma\X(\sigma)=\Fr_\rho^TR^T\X(\sigma)=\Fr_\rho^T\,V\X(\rho)V^\dagger,
$$ 
and invertibility of $\Fr_\rho$ gives $\X(\sigma)=R\,V\X(\rho)V^\dagger$.
Since every rotation $R\in\mathrm{SO}(3)$ is induced by conjugation with some $U\in\mathrm{SU}(2)$, choose $U$ such that $U\sigma_jU^\dagger=\sum_iR_{ij}\sigma_i$. Using the Pauli decomposition of $\rho$, we obtain
$$
\begin{aligned}
	&(U\otimes V)\rho(U\otimes V)^\dagger\\
	&=\frac12\left[
	\id_2\otimes V\rho_B V^\dagger
	+\sum_{i=1}^3\sigma_i\otimes
	\left(\sum_{j=1}^3R_{ij}VX_j(\rho)V^\dagger\right)
	\right]\\
	&=\frac12\left[
	\id_2\otimes \sigma_B
	+\sum_{i=1}^3\sigma_i\otimes X_i(\sigma)
	\right]\\
	&=\sigma.
\end{aligned}
$$
The second equality follows from $\sigma_B=V\rho_B V^\dagger$ and the relation$\bm{X}(\sigma)=R\,V\bm{X}(\rho)V^\dagger$ established above. Hence $\rho$ and $\sigma$ are LU equivalent.
\end{proof}

Theorem~\ref{thm:compression} replaces the action of $\mathrm{SU}(2)\times \mathrm{U}(d)$ on $2d\times2d$ matrices by the action of $\mathrm{U}(d)$ on four $d\times d$ Hermitian matrices.
The nondegeneracy condition need only be imposed on one state, since the comparison conditions in the theorem imply that the two states have the same value of $\Delta_{\bm{v}}$. The proof also shows how to reconstruct the qubit unitary $U$ once a unitary $V$ satisfying the simultaneous unitary similarity conditions has been found.

\begin{corollary}\label{cor:explicit}
Let $R=\Fr_{\vv}(\sigma)\Fr_{\vv}(\rho)^{-1}$, $\bm{v}$ be an equivariant map and $\Delta_{\bm{v}}(\rho)>0$. If $\rho\sim_{\mathrm{LU}}\sigma$ and $V\in\mathrm{U}(d)$ satisfies the simultaneous unitary similarity conditions, then $\sigma=(U\otimes V)\rho(U\otimes V)^\dagger$, where $U\in\mathrm{SU}(2)$ is chosen to satisfy $U\sigma_jU^\dagger=\sum_iR_{ij}\sigma_i$ for $j=1,2,3$.
\end{corollary}

For the Bloch-vector choice $\bm v=\bm a$, we next show that
the nondegeneracy condition $\Delta_{\bm a}>0$ holds generically
among full-rank states.

\begin{proposition}\label{prop:generic}
Let $d\geqslant2$, and let $\mathcal D_{+}=\{\rho\in\mathrm D(\mathbb C^2\otimes\mathbb C^d):\rho>0\}$ be the full-rank state space. Define $\Delta_{\bm{a}}(\rho)=\|\bm{a}(\rho)\times G(\rho)\bm{a}(\rho)\|^2$ and $\mathcal U_{\Delta_{\bm{a}}}=\{\rho\in \mathcal D_{+}:\Delta_{\bm{a}}(\rho)>0\}$. Then $\mathcal U_{\Delta_{\bm{a}}}$ is an open dense subset of full measure in $\mathcal D_{+}$.
\end{proposition}

\begin{proof}
$\Delta_{\bm{a}}(\rho)$ is a nonnegative polynomial of degree $8$ in the entries of $\rho$. The zero set of a polynomial that does not vanish identically is closed, nowhere dense, and of Lebesgue measure zero. It suffices to exhibit one full-rank state with $\Delta_{\bm{a}}>0$, which implies $\Delta_{\bm{a}}\not\equiv0$.

Let $H=\diag(1,-1,0,\dots,0)$, $\rho_B=\id/d$, $X_1=\varepsilon(\id+H)$, $X_2=\varepsilon(\id+2H)$, and $X_3=0$, with $\varepsilon>0$.
Then $\av=\varepsilon d(1,1,0)^T$, $G_{11}=\varepsilon^2(d+2)$, $G_{22}=\varepsilon^2(d+8)$, $G_{12}=\varepsilon^2(d+4)$. These expressions give $G\bm{a}=\varepsilon^3d(2d+6,\,2d+12,\,0)^T,\bm{a}\times G\bm{a}=(0,\,0,\,6\varepsilon^4d^2)^T$, and therefore 
$$
\Delta_{\bm{a}}(\rho)=\|\bm{a}\times G\bm{a}\|^2=36\varepsilon^8d^4>0.
$$

Since 
$$
\rho=\frac12
\begin{pmatrix}
	\frac{1}{d}\id&X_1-iX_2\\
	X_1+iX_2&\frac{1}{d}\id
\end{pmatrix}.
$$
with $X_1$ and $X_2$ diagonal, a suitable reordering of the basis vectors puts $\rho$ into block-diagonal form with the $2\times2$ blocks $\frac12[\frac{1}{d}\id+x_{1k}\sigma_x + x_{2k}\sigma_y]$, where $x_{1k}=(X_1)_{kk},~x_{2k}=(X_2)_{kk}$. For each $k=0,\ldots,d-1$, the two eigenvalues of the $k$-th block are $\frac12\left(\frac1d\pm\sqrt{x_{1k}^2+x_{2k}^2}\right)$. Since $\sqrt{x_{1k}^2+x_{2k}^2}\leqslant\sqrt{13}\,\varepsilon$, all eigenvalues of every block are strictly positive whenever $\sqrt{13}\,\varepsilon<1/d$. Hence $\rho$ is positive definite and therefore has full rank.
\end{proof}

The zero set $\{\rho\in \mathcal D_{+}:\Delta_{\bm{a}}(\rho)=0\}$ consists precisely of states for which $\bm{a}=0$, or $\bm{a}\neq0$ is an eigenvector of $G$. The first condition is equivalent to the qubit marginal being maximally mixed, while the second means that $G\bm{a}$ is parallel to $\bm{a}$. In either case, the columns of $F_{\bm{a}}$ are linearly dependent, so reconstruction using its inverse is unavailable. These states may still be full rank. For some of them, another equivariant map may yield an invertible $F_{\bm{v}}$, motivating the alternative construction introduced later for locally maximally mixed states.

\subsection{A finite polynomial separator}
\label{sec:separator}

We now express the simultaneous unitary similarity condition for the four operators $\rho_B,C_1,C_2,C_3$ as equality of finitely many polynomial LU invariants. Choose $\bm{v}=\bm{a}$, use the corresponding compressed operators $C_1,C_2,C_3$, and set $C_0:=\rho_B$.

For a word $w=i_1\cdots i_k$ of length $k$ over the alphabet $\{0,1,2,3\}$, define
$$
w(C_0,C_1,C_2,C_3):=C_{i_1}\cdots C_{i_k}.
$$
The corresponding trace word is $\operatorname{Tr}(C_{i_1}\cdots C_{i_k})$. By Lemma~\ref{lem:lengthbound}, it suffices to consider words with $1\leqslant k\leqslant N(d)$. These form the finite set
$$
\mathcal A_d:=\bigcup_{k=1}^{N(d)}\{0,1,2,3\}^k.
$$

Two words in $\mathcal A_d$ are called cyclically equivalent if they have the same length and one can be obtained from the other by a cyclic shift. Since trace is invariant under cyclic permutations, words in the same equivalence class give the same trace. For example, the words $012,120$, and $201$ satisfy
$\operatorname{Tr}(\rho_B C_1C_2)
=\operatorname{Tr}(C_1C_2\rho_B)
=\operatorname{Tr}(C_2\rho_B C_1)$.

We therefore select the lexicographically smallest word from each cyclic equivalence class in $\mathcal A_d$ and denote the resulting set of representatives by $\mathfrak W_d$. Define the family indexed by $\mathfrak W_d$ as
$$
\bm{\mathcal W}_d(\rho):=
\bigl(
\operatorname{Tr}w(\rho_B,C_1,C_2,C_3)
\bigr)_{w\in\mathfrak W_d}.
$$
These trace functions form a finite family of polynomial LU invariants.

\begin{theorem}
\label{thm:separator}
Let $\rho,\sigma\in\mathrm D(\C^2\otimes\C^d)$ with $\Delta_{\bm{a}}(\rho)>0$.
Then $\rho\LUeq\sigma$ if and only if $\bm{\mathcal W}_d(\rho)=\bm{\mathcal W}_d(\sigma)$.
\end{theorem}

\begin{proof}
Necessity is Lemma~\ref{lem:covariance}.
Conversely, if $\bm{\mathcal W}_d(\rho)=\bm{\mathcal W}_d(\sigma)$, all trace words of the Hermitian tuples $(\rho_B,C_1,C_2,C_3)$ agree, because words of length $\leqslant N(d)$ generate the invariant algebra.
By Lemma 1, the two Hermitian tuples are simultaneously unitarily similar. Applying Theorem~\ref{thm:compression} then yields $\rho\sim_{\mathrm{LU}}\sigma$, completing the proof.
\end{proof}

Table~\ref{tab:comparison} places the result among existing approaches to LU classification of mixed states. The same invariant family also determines whether the nondegeneracy condition \(\Delta_{\bm{a}}>0\) is satisfied. For the Bloch-vector choice \(\bm{v}=\bm{a}\), Eq.~\eqref{eq:FtF} gives
$$
\Delta_{\bm{a}}=\operatorname{Tr}(C_1)\operatorname{Tr}(C_1C_2)-\bigl(\operatorname{Tr}(C_1^2)\bigr)^2.
$$
All three trace quantities on the right are components of $\bm{\mathcal W}_d(\rho)$, corresponding to words of length at most two. Hence the condition $\Delta_{\bm{a}}(\rho)>0$ can be checked directly from $\bm{\mathcal W}_d(\rho)$.

For qubit-qutrit states $N(3)=6$, so words of length at most six suffice, against the bound $N(6)\leqslant36$ of Corollary~\ref{cor:ordinary-finite} for the marginal words. Every entry of $\bm{\mathcal W}_3$ is a polynomial of degree at most $30$ in the entries of $\rho$.

On four letters, there are $1016$ cyclic classes of words of
length at most six. Reversal conjugates the trace because the
letters are Hermitian, so $655$ representatives suffice.
For words of length greater than three, we discard those containing
three consecutive copies of the same letter $M$ in cyclic order.
The Cayley--Hamilton identity reduces each such trace to shorter
traces, using the power traces of $M$ up to degree three.
We therefore retain the four pure cubic traces. The numbers of
retained representatives by length are $4,10,20,39,96,300$,
giving $469$ trace quantities with the same separating property
as $\bm{\mathcal W}_3$.

The following examples compare the separating power of the ordinary marginal words and the Bloch-based compressed trace words in $\bm{\mathcal W}_3$.

\begin{example}\label{ex:bloch-only}
Let
$$
\begin{gathered}
H_1=\begin{bmatrix}27&1&0\\1&20&0\\0&0&13\end{bmatrix},
~H_2=\begin{bmatrix}18&-1&0\\-1&13&0\\0&0&9\end{bmatrix},~
T_\pm=\begin{bmatrix}1&1&\pm1\\1&-1&\pm1\\1&1&0\end{bmatrix},
\end{gathered}
$$
and define
$$
\rho_\pm=\frac{1}{100}
\begin{bmatrix}
		H_1&T_\pm\\
		T_\pm^T&H_2
\end{bmatrix}.
$$
Both matrices have trace one and are positive definite by strict
diagonal dominance. Their marginals are
$$
\rho_A=\frac1{100}\diag(60,40),	\qquad	\rho_B=\frac1{100}\diag(45,33,22).
$$
Both marginal spectra are simple, but the coherence graph has only	the edge $\{1,2\}$. The unitary
$W_*=\diag(1,1,1,1,1,-1)$ conjugates $\rho_+$ to $\rho_-$ and commutes with both lifted marginals. Hence it simultaneously
conjugates the canonical triples, and all ordinary marginal words 	agree.
	
For both states, $\bm a=20\bm e_3/100$, $100^2 G_{13}=12,G_{23}=0$, and $100^2 G_{33}=154$. Consequently,
$$
G\bm a=\frac{(240,0,3080)^T}{100^3},	\qquad	\Delta_{\bm a}=\frac{4800^2}{100^8}>0.
$$
The values of $100^2 G_{11}$ are $32$ for $\rho_+$ and $16$ for $\rho_-$. Since $C_2=(240X_1+3080X_3)/100^3$, we obtain
$$
\operatorname{Tr}\!\bigl(C_2(\rho_+)^2\bigr)	-\operatorname{Tr}\!\bigl(C_2(\rho_-)^2\bigr)	=\frac{240^2(32-16)}{100^8}\neq0.
$$	
Thus the Bloch-based criterion applies, and the length-two trace	word $\operatorname{Tr}(C_2^2)$ distinguishes the two LU orbits.
\end{example}

Conversely, Example~\ref{ex:ordinary-only} gives two states that ordinary marginal words distinguish but for which all trace values in $\bm{\mathcal W}_3$ agree.

\begin{example}\label{ex:ordinary-only}
With $H_1$ and $H_2$ as in Example~\ref{ex:bloch-only}, let $L=E_{23}+E_{32}$, where $E_{ij}$ denotes a matrix unit.
Define
$$
\widetilde\rho_0=\tfrac1{100}
\begin{pmatrix}H_1+L&0\\0&H_2-L\end{pmatrix},
~\widetilde\rho_1=\tfrac1{100}
\begin{pmatrix}H_1+L&E_{13}\\E_{31}&H_2-L\end{pmatrix}.
$$
Both are again positive-definite density matrices with the same
simple marginals as in Example~\ref{ex:bloch-only}. Their coherence
graph is connected, with edges $\{1,2\}$ and $\{2,3\}$.
The ordinary marginal word $B_{00}(\rho)=\operatorname{Tr}(\rho^2)$
distinguishes the two states, since
$$
B_{00}(\widetilde\rho_1)-B_{00}(\widetilde\rho_0)=\frac{2}{100^2}.
$$
For both states, $G_{13}=G_{23}=0$. Indeed, $X_1$ and $X_2$ can be nonzero only at positions $(1,3)$ and $(3,1)$, where
$X_3$ vanishes. Thus $G\bm a=G_{33}\bm a$ and
$\Delta_{\bm a}=0$. Since the states have the same
$X_3, G_{33},\bm a$, and $\rho_B$, their
Bloch-compressed tuples $(\rho_B,a_3X_3,a_3G_{33}X_3,0)$
coincide. Hence all their $\bm{\mathcal W}_3$ values agree.
\end{example}

In each of Examples~\ref{ex:bloch-only} and~\ref{ex:ordinary-only},
one family distinguishes a pair of LU-inequivalent states, while
every invariant in the other family takes the same value on both
states. The roles of the two families are reversed between the
examples. Thus the two families provide complementary criteria
for distinguishing LU orbits.

\section{Characterization of LU Equivalence for Generic Qubit–Qutrit States}\label{sec:holonomy}

\subsection{Fixing eigenvector phases using the coherence graph}
Theorem~\ref{thm:compression} reduces the local unitary equivalence problem to the simultaneous unitary similarity problem for the tuple $\rho_B,C_1,C_2,C_3$. When $\rho_B$ has a simple spectrum, its eigenvectors retain phase freedom after diagonalization. We use the coherence graph to fix these phases.

Suppose $\rho_B$ has simple spectrum $\beta_1>\dots>\beta_d$ with spectral projectors $Q_i$.
Diagonalizing $\rho_B$ with ordered eigenvalues fixes $V$ up to the phases $\ket{i}\mapsto e^{i\theta_i}\ket{i}$ of the eigenvectors, a residual group $\mathrm{U}(1)^d/\mathrm{U}(1)$.
In the eigenbasis $|i\rangle$ of $\rho_B$, write $c_{ij}=\langle i|C_1|j\rangle$. The eigenvectors may be rephased as $|i\rangle\mapsto e^{i\theta_i}|i\rangle$ without changing the diagonal form of $\rho_B$. Under this change of basis, $c_{ij}\longmapsto e^{i(\theta_j-\theta_i)}c_{ij}$.

The nonzero entries $c_{ij}$ define a graph whose vertices are the eigenspaces of $\rho_B$, with an edge $\{i,j\}$ whenever $c_{ij}\neq0$ and $i\neq j$. On each edge of the graph, rephasing the eigenvectors multiplies $c_{ij}$ by $e^{i(\theta_j-\theta_i)}$.

\begin{proposition}
\label{prop:support}
If $\bm{a}\neq0$ and $\rho_B$ has simple spectrum, then the graph with an edge $\{i,j\}$ whenever $c_{ij}\neq0$ and $i\neq j$ is precisely the coherence graph $\Gamma_\rho$.
\end{proposition}

\begin{proof}
Let $\widetilde\rho$ be the matrix of $\rho_{AB}$ in the product eigenbasis of $\rho_A$ and $\rho_B$. Its Pauli decomposition is
$$
\widetilde\rho
=\frac12\left(
\id_2\otimes\widetilde{\rho}_B
+\sigma_x\otimes\widetilde X_1
+\sigma_y\otimes\widetilde X_2
+\sigma_z\otimes\widetilde X_3
\right),
$$
where the Pauli matrices have their standard form in the eigenbasis of $\rho_A$, and $\widetilde{\rho}_B,\widetilde X_i$ are $d\times d$ matrices expressed in the eigenbasis of $\rho_B$. 

In particular, $\widetilde{\rho}_B=\operatorname{diag}(\beta_1,\ldots,\beta_d).$
Substituting the Pauli matrices gives
$$
\widetilde\rho
=\frac12
\begin{pmatrix}
	\widetilde{\rho}_B+\widetilde X_3
	&
	\widetilde X_1-i\widetilde X_2\\[1mm]
	\widetilde X_1+i\widetilde X_2
	&
	\widetilde{\rho}_B-\widetilde X_3
\end{pmatrix}.
$$
Hence, $R_{00}=\frac12(\widetilde{\rho}_B+\widetilde X_3).$ 

Order the eigenbasis of $\rho_A$ so that the larger eigenvalue $alpha_0$ comes first. The Bloch vector in this basis is $\widetilde{\bm{a}}
=(0,0,\alpha_0-\alpha_1)
=(0,0,\|\bm{a}\|).$ Thus, the matrix of the compressed operator $C_1$ in the eigenbasis of $\rho_B$ is
$$
\widetilde C_1
=\sum_i\widetilde a_i\widetilde X_i
=\|\bm{a}\|\widetilde X_3.
$$
Since $\widetilde{\rho}_B$ is diagonal, $(\widetilde{\rho}_B)_{jk}=0$ for $j\neq k$, and therefore
$$
(\widetilde C_1)_{jk}
=2\|\bm{a}\|(R_{00})_{jk}.
$$
As $\|\bm{a}\|>0, c_{jk}:=(\widetilde C_1)_{jk}\neq0$ if and only if $(R_{00})_{jk}\neq0$. Therefore, the graph defined by the nonzero off-diagonal entries $c_{jk}$ is precisely $\Gamma_\rho$.
\end{proof}

By Proposition~\ref{prop:support}, the edges of $\Gamma_\rho$
can be read off from the nonzero off-diagonal entries of $C_1$. When $\Gamma_\rho$ is connected, choose a spanning tree and adjust the phases of the eigenvectors so that $c_{ij}$ is positive real on every edge of the spanning tree. Thereafter, any rephasing that preserves this condition must multiply all eigenvectors by the same phase factor and therefore leaves the matrix entries associated with edges outside the spanning tree unchanged.

After fixing the matrix entries associated with all edges of the spanning tree to be positive real, the phase of each edge outside the spanning tree equals the gauge-invariant phase of a closed cycle. This cycle consists of that edge and the unique path in the spanning tree connecting its endpoints. Since all matrix entries along this path are positive real, the cycle phase comes entirely from the edge outside the spanning tree.

\subsection{A criterion based on 24 real invariants}

The preceding subsection used the coherence graph to address the phase freedom of the eigenvectors of $\rho_B$. For qubit–qutrit states, we further construct a smaller set of scalar invariants to characterize the simultaneous unitary similarity class of the tuple $\rho_B,C_1,C_2,C_3$ in Theorem~\ref{thm:compression}, thereby obtaining a more concise local unitary equivalence criterion.

When $d=3$, a three-vertex graph is connected if and only if there exists a vertex connected to both of the other two vertices. These two edges form a spanning tree centered at that vertex.
For a qubit–qutrit state with $c_{12}c_{13}\neq0$, the coherence graph is connected. We fix the phase so that $c_{12},c_{13}>0$. The cases centred at vertices $2$ and $3$ follow by relabelling the vertices.

The moduli and the loop phase are recovered from the basis-independent invariants
\begin{equation}
  \begin{aligned}
  m_{1j}&=\operatorname{Tr}(Q_1C_1Q_jC_1)=|c_{1j}|^2,\\
  h&=\operatorname{Tr}(Q_1C_1Q_2C_1Q_3C_1)=c_{12}c_{23}c_{31}.
  \end{aligned}
  \label{eq:h}
\end{equation}
In the gauge above, $c_{23}=h/\sqrt{m_{12}m_{13}}$, which may vanish.

Once $C_1$ is fixed, the other two operators are recovered from the relative invariants
\begin{eqnarray}  \label{eq:z}
  d_{r,i}&=&\operatorname{Tr}(Q_iC_r), ~~
  z^{(r)}_{1j}=\operatorname{Tr}(Q_1C_rQ_jC_1)=(C_r)_{1j}\,\overline{c_{1j}},\nonumber\\
  y^{(r)}&=&\operatorname{Tr}(Q_2C_rQ_3C_1Q_1C_1)=(C_r)_{23}\,c_{31}c_{12}.
\end{eqnarray}
For $r=2,3$, the matrix entries $(C_r)_{12}$ and $(C_r)_{13}$ can be recovered from $z^{(r)}_{12}$ and $z^{(r)}_{13}$, respectively, while $(C_r)_{23}$ can be recovered from $y^{(r)}$.

The projectors are polynomials in $\rho_B$, $Q_i=\prod_{j\ne i}(\rho_B-\beta_j\id)/(\beta_i-\beta_j)$, so every quantity in Eqs.~\eqref{eq:h} and \eqref{eq:z} is a combination of traces $\operatorname{Tr}(\rho_B^{p_0}C_{r_1}\rho_B^{p_1}C_{r_2}\cdots)$ with coefficients rational in the spectrum of $\rho_B$.
They depend on the ordered eigenvalues of $\rho_B$ and are in general not polynomial in $\rho$.


The compressed operators obey three trace identities,
\begin{equation}
  \operatorname{Tr} C_2=\operatorname{Tr} C_1^2,
  \qquad
  \operatorname{Tr} C_3=0,
  \qquad
  \operatorname{Tr}(C_1C_3)=0.
  \label{eq:identities}
\end{equation}
The first identity follows from $a_i=\operatorname{Tr}(X_i)$
and $G_{ij}=\operatorname{Tr}(X_iX_j)$. The other two follow
because $\bm a\times G\bm a$ is orthogonal to both $\bm a$
and $G\bm a$.
In the eigenbasis of $\rho_B$, the tuple is described by $30$ real parameters. Choosing the phases of the eigenvectors so that $c_{12},c_{13}>0$ fixes two phase degrees of freedom. Taking into account $\operatorname{Tr}(\rho_B)=1$ and the three identities above, the formal parameter count is $24$.

Let $\mathcal U_1$ be the open set of qubit-qutrit states with $\Delta_{\bm{a}}>0$, simple spectrum of $\rho_B$, and $c_{12}c_{13}\neq0$ in the eigenbasis of $\rho_B$. Define $\Phifp(\rho)\in\R^{24}$ by the entries of Table~\ref{tab:fingerprint}.
Define $\mathcal U_2$ and $\mathcal U_3$ analogously, with vertices $2$ and $3$ as their respective centres. Then $\mathcal U=\mathcal U_1\cup\mathcal U_2\cup\mathcal U_3$ is the set of states with $\Delta_{\bm{a}}>0$, simple spectrum of $\rho_B$, and connected $\Gamma_\rho$.

Since the quantities $|c_{ij}|^2$ are LU invariant, LU-equivalent states $\rho$ and $\sigma$ satisfy $\rho\in\mathcal U_i$ if and only if $\sigma\in\mathcal U_i$, for each $i=1,2,3$.

\begin{table}[t]  \caption{The coordinates of $\Phifp$ in the chart centred at vertex $1$. “Copies” gives an upper bound on the number of coherent copies of \(\rho\) used in any single cycle test for the direct implementation in Sec.~\ref{sec:operational}.}
  \label{tab:fingerprint}
  \begin{ruledtabular}
  \begin{tabular}{llcc}
    Quantity & Definition & Real dim. & Copies \\
    \colrule
    $\beta_1,\beta_2$ & eigenvalues of $\rho_B$ & 2 & 3 \\
    $d_{1,i}$, $i=1,2,3$ & $\operatorname{Tr}(Q_iC_1)$ & 3 & 3 \\
    $d_{2,i},d_{3,i}$, $i=1,2$ & $\operatorname{Tr}(Q_iC_r)$ & 4 & 3 \\
    $m_{12},m_{13}$ & $\operatorname{Tr}(Q_1C_1Q_jC_1)$ & 2 & 6 \\
    $h$ & $\operatorname{Tr}(Q_1C_1Q_2C_1Q_3C_1)$ & 2 & 9 \\
    $z^{(2)}_{12},z^{(2)}_{13}$ & $\operatorname{Tr}(Q_1C_2Q_jC_1)$ & 4 & 6 \\
    $y^{(2)}$ & $\operatorname{Tr}(Q_2C_2Q_3C_1Q_1C_1)$ & 2 & 9 \\
    $z^{(3)}_{13}$ & $\operatorname{Tr}(Q_1C_3Q_3C_1)$ & 2 & 6 \\
    $\operatorname{Im} z^{(3)}_{12}$ & $\operatorname{Im}\operatorname{Tr}(Q_1C_3Q_2C_1)$ & 1 & 6 \\
    $y^{(3)}$ & $\operatorname{Tr}(Q_2C_3Q_3C_1Q_1C_1)$ & 2 & 9 \\
    \colrule
    Total & & 24 &
  \end{tabular}
  \end{ruledtabular}
\end{table}

Theorem \ref{thm:compression} reduces the LU-equivalence problem to determining whether a single unitary $V$ simultaneously conjugates $\rho_B$ and the compressed operators $C_1,C_2,C_3$. Even after diagonalizing $\rho_B$, there remains a freedom to choose the phases of its eigenvectors. On $\mathcal U_1$, the conditions $c_{12},c_{13}\neq0$ allow us to fix their relative phases by requiring $c_{12},c_{13}>0$. This choice determines the eigenbasis up to a common phase, which does not affect the matrix representations of the compressed operators. The 24 LU invariants collected in $\bm{\Phi}_{24}$, listed in Table \ref{tab:fingerprint}, determine the resulting canonical tuple. This leads to the following criterion.

\begin{theorem}
\label{thm:fingerprint}
For $\rho,\sigma\in\mathcal U_1$, $\rho\LUeq\sigma$ if and only if $\Phifp(\rho)=\Phifp(\sigma)$.
The same holds for the charts on $\mathcal U_2$ and $\mathcal U_3$.
\end{theorem}

The proof in Appendix~\ref{app:proofs} reconstructs the tuple $(\rho_B,C_1,C_2,C_3)$ in the eigenbasis of $\rho_B$ chosen so that $c_{12},c_{13}>0$ from $\bm{\Phi}_{24}$. If $\bm{\Phi}_{24}(\rho)=\bm{\Phi}_{24}(\sigma)$, the two tuples in these chosen eigenbases coincide. Writing $W_\rho$ and $W_\sigma$ for the corresponding eigenbasis matrices of $\rho_B$ and $\sigma_B$, respectively, $V=W_\sigma W_\rho^\dagger$ simultaneously conjugates their tuples. Theorem~\ref{thm:compression} then gives $\rho\sim_{\mathrm{LU}}\sigma$.

Table~\ref{tab:levels} compares the three
LU-equivalence criteria for generic
qubit--qutrit states.

\begin{table*}[tb]\caption{Three LU-separating descriptions for generic qubit--qutrit states. “Copies/test” gives upper bounds on the number of coherent copies used in a single cycle test for the implementations in Sec.~\ref{sec:operational}. These bounds are not claimed to be optimal and do not give the total sample count.}
	\label{tab:levels}
	\begin{ruledtabular}
		\begin{tabular}{llll}
			& $B_w$ & $\bm{\mathcal W}_3$ & $\bm{\Phi}_{24}$ \\
			\colrule
			Domain
			& $\Gamma_\rho$ connected\footnotemark[1]\footnotemark[2]
			& $\Delta_{\bm{a}}>0$
			& $\Delta_{\bm{a}}>0$, $\Gamma_\rho$ connected\footnotemark[2] \\
			Operators used
			& $Y_0,Y_1,Y_2$
			& $\rho_B,C_1,C_2,C_3$
			& $Q_1,Q_2,Q_3,C_1,C_2,C_3$ \\
			Matrix size
			& $6\times6$
			& $3\times3$
			& $3\times3$ \\
			Polynomial in $\rho$
			& yes
			& yes
			& generally no \\
			Maximum factors in a defining trace
			& $\leqslant36$
			& $\leqslant6$
			& $\leqslant6$ \\
			Copies/test
			& $\leqslant36$
			& $\leqslant6$
			& $\leqslant9$ \\
			Number of values
			& $\leqslant\sum_{k=1}^{36}3^k$
			& $1016$ ($469$ suffice)
			& $24$ \\
		\end{tabular}
		\footnotetext[1]{With simple spectra of $\rho_A$.}
		\footnotetext[2]{With simple spectra of $\rho_B$.}
	\end{ruledtabular}
\end{table*}

\section{Locally Maximally Mixed States and Limitations of the Criteria}\label{sec:lmm}

A state is locally maximally mixed (LMM) if $\rho_A=\id/2$ and $\rho_B=\id/d$, i.e., $\av=0$ and $\rho_B=\id/d$. For such states, $\Delta_{\bm{a}}$ constructed from the Bloch vector vanishes identically. Since $\rho_B$ has a degenerate spectrum, the spectral coordinates previously constructed from its eigenbasis are unavailable. The ordinary marginal words reduce to the spectral moments $\operatorname{Tr}(\rho^k)$. For qubit-qutrit LMM states, these spectral moments provide at most five independent parameters, whereas the generic LU orbit space has dimension at least $13$ \cite{ZhangXie2026insufficient}.

We first introduce a cubic equivariant vector $\bm{\tau}$ to apply the compression method to generic full-rank LMM states. We then construct a spectral separator for LMM states on a suitable open set. Finally, we explain why exceptional states with continuous rotational stabilizers cannot be covered by the compression method based on any equivariant vector.

\subsection{A cubic equivariant vector for LMM states}
Let $S_{\bm X}=\sum_jX_j^2$. Under a local unitary transformation, $X_i'=\sum_jR_{ij}VX_jV^\dagger$. Since the rotation matrix is orthogonal, $\sum_iR_{ij}R_{ik}=\delta_{jk}$, and hence
$$
\begin{aligned}
	S'_{\bm X}
	&=\sum_i(X_i')^2\\
	&=V\left(\sum_{j,k}\sum_iR_{ij}R_{ik}X_jX_k\right)V^\dagger\\
	&=V\left(\sum_jX_j^2\right)V^\dagger
	=VS_{\bm X}V^\dagger.
\end{aligned}
$$
Define $\tau_i=\operatorname{Tr}(X_iS_{\bm X})$. Then
$$
\tau_i'
=\operatorname{Tr}(X_i'S'_{\bm X})
=\sum_jR_{ij}\operatorname{Tr}(X_jS_{\bm X})
=\sum_jR_{ij}\tau_j.
$$
Thus $\bm{\tau}$ is an equivariant vector. Since each $X_i$ is linear in $\rho$ and $S_{\bm X}$ is quadratic, $\bm{\tau}$ is cubic in $\rho$. The compressed operators $C_1^{(\bm{\tau})}, C_2^{(\bm{\tau})}, C_3^{(\bm{\tau})}$ defined by Eq.~\eqref{eq:Cr} have degrees $4,6$, and $9$, respectively, in the entries of $\rho$.
More generally $\bm{v}^{(r)}=(\operatorname{Tr}(X_iS^r_{\bm X}))_{i=1}^3$ is an equivariant vector for every integer $r\geqslant0$, with $\bm{v}^{(0)}=\av$ and $\bm{v}^{(1)}=\tauv$.

\begin{proposition}\label{prop:lmm-generic}
The set $\{\rho\in \mathcal{D}(\C^2\otimes\C^3):\Delta_{\bm{\tau}}(\rho)>0, \rho_A=\frac{\id_2}{2},
\rho_B=\frac{\id_3}{3}\}$ is open, dense, and of full measure in the space of LMM states on $\C^2\otimes\C^3$.
\end{proposition}

\begin{proof}
Let
$$
\mathcal X_{\mathrm{LMM}}
=
\left\{
X=X^\dagger:\operatorname{Tr}X=1,
\operatorname{Tr}_B X=\tfrac{\id_2}{2},
\operatorname{Tr}_A X=\tfrac{\id_3}{3}
\right\}
$$
be the real affine space containing all qubit–qutrit LMM states. Since
$\Delta_{\bm{\tau}}=\|\bm{\tau}\times G\bm{\tau}\|^2$
is a real polynomial on $\mathcal X_{\mathrm{LMM}}$, we first show that it is not identically zero.

Let $M_k$ denote the Gell-Mann matrices, and choose
$$
\begin{aligned}
X_1&=\varepsilon(M_3+M_7),& X_2&=\varepsilon M_5,\\
X_3&=\varepsilon(M_2+M_6),& \rho_B&=\frac{\id_3}{3}.
\end{aligned}
$$
Define
$$
\rho_\varepsilon
=\frac12\left(
\id_2\otimes \rho_B+\sum_{i=1}^3\sigma_i\otimes X_i
\right).
$$
Since each $X_i$ is traceless, the marginals of $\rho_\varepsilon$ are $\id_2/2$ and $\id_3/3$, respectively. At $\varepsilon=0$, we have $\rho_\varepsilon=\id_6/6$. Hence, for sufficiently small nonzero real number $\varepsilon,\rho_\varepsilon$ is a positive-definite LMM state. A direct calculation gives
$$
\begin{gathered}
G=\varepsilon^2\operatorname{diag}(4,2,4),\quad
\bm{\tau}=\varepsilon^3(-3,2,0)^T,\\
\Delta_{\bm{\tau}}=144\varepsilon^{16}>0.
\end{gathered}
$$
Thus, $\Delta_{\bm{\tau}}$ is not identically zero on $\mathcal X_{\mathrm{LMM}}$.

By Lemma 2.2 of Ref. \cite{PinedaMontoya2026}, the zero set of a nonzero real polynomial is closed, has Lebesgue measure zero, and has empty interior. Since $\Delta_{\bm{\tau}}(X)\geqslant0$, the set
$$
\mathcal O
:=\left\{X\in\mathcal X_{\mathrm{LMM}}:
\Delta_{\bm{\tau}}(X)>0\right\}
$$
is open, dense, and of full measure in $\mathcal X_{\mathrm{LMM}}$.

Let $\mathcal D_{\mathrm{LMM}}=\mathcal X_{\mathrm{LMM}}\cap\mathrm D(\mathbb C^2\otimes\mathbb C^3)$
be the space of LMM states. Then $\mathcal O\cap\mathcal D_{\mathrm{LMM}}$ is open in $\mathcal D_{\mathrm{LMM}}$. Its complement in $\mathcal D_{\mathrm{LMM}}$ is contained in the zero-measure set $\{X:\Delta_{\bm{\tau}}(X)=0\}$ in $\mathcal X_{\mathrm{LMM}}$. Hence $\mathcal O\cap\mathcal D_{\mathrm{LMM}}$ has full measure in $\mathcal D_{\mathrm{LMM}}$.

It remains to prove density. For any $\rho\in\mathcal D_{\mathrm{LMM}}$, set
$$
\rho_t=(1-t)\rho+t\frac{\id_6}{6},
\qquad 0<t<1.
$$
Then $\rho_t$ is still an LMM state and $\rho_t\geqslant\frac{t}{6}\id_6>0.$ Thus, there is an open neighborhood of $\rho_t$ in $\mathcal X_{\mathrm{LMM}}$ consisting entirely of LMM states. Since $\mathcal O$ is dense in $\mathcal X_{\mathrm{LMM}}$, $\rho_t$ can be approximated by states in $\mathcal O\cap\mathcal D_{\mathrm{LMM}}$. Moreover, $\rho_t\to\rho$ as $t\to0^+$. Hence, $\mathcal O\cap\mathcal D_{\mathrm{LMM}}$ is dense in $\mathcal D_{\mathrm{LMM}}$.

Therefore, the LMM states satisfying $\Delta_{\bm{\tau}}>0$ form an open, dense, full-measure subset of the space of LMM states.
\end{proof}

Although the Bloch vector vanishes on every LMM state, Proposition~\ref{prop:lmm-generic} shows that the cubic vector $\bm{\tau}$ allows Theorem~\ref{thm:compression} to be applied to generic LMM states.

For qubit–qutrit LMM states satisfying $\Delta_{\bm{\tau}}>0$, Theorem~\ref{thm:compression} reduces LU equivalence to equality of $s_{\bm{\tau}}=\|\bm{\tau}\|^2$ and simultaneous unitary similarity of $(C_1^{(\bm{\tau})},C_2^{(\bm{\tau})},C_3^{(\bm{\tau})})$. The operator $\rho_B=\id_3/3$ is fixed for all LMM states. By Corollary~\ref{cor:sus-length} and $N(3)=6$, the compressed Hermitian triples are simultaneously unitarily similar if and only if their trace words of length at most six agree.

Hence a finite LU criterion on this set is given by
$$
\{s_{\bm{\tau}}\}\ \cup\
\left\{\operatorname{Tr}w(C_1^{(\bm{\tau})},C_2^{(\bm{\tau})},C_3^{(\bm{\tau})})\mathrel{:}|w|\leqslant 6\right\}.
$$
We list $s_{\bm{\tau}}$ explicitly because Theorem~\ref{thm:compression} requires it. Unlike the Bloch-vector case, $s_{\bm{\tau}}$ cannot be obtained by $\operatorname{Tr}C_1^{(\bm{\tau})}=\sum_i\tau_i\operatorname{Tr}(X_i)=\bm{\tau}\cdot\bm{a}=0$.

\subsection{Spectral coordinates for the LMM states}
The preceding subsection gives a finite LU criterion based on compressed trace words and the scalar $s_{\bm{\tau}}$ whenever $\Delta_{\bm{\tau}}>0$. We now obtain a criterion using only 16 real invariants by imposing two additional conditions. Let $\mathcal U_{\bm{\tau}}$ be the subset of $\mathcal D_{\mathrm{LMM}}$ on which $\Delta_{\bm{\tau}}>0,C_1^{(\bm{\tau})}$ has simple spectrum, and every off-diagonal entry of $C_2^{(\bm{\tau})}$ in an eigenbasis of $C_1^{(\bm{\tau})}$ is nonzero.

\begin{proposition}\label{prop:lmm-spectral-generic}
The set $\mathcal U_{\bm{\tau}}$ is an open, dense, full-measure subset of $\mathcal D_{\mathrm{LMM}}$.
\end{proposition}

\begin{proof}
In an eigenbasis of $C_1^{(\bm{\tau})}$ with eigenvalues
$\mu_1,\mu_2,\mu_3$, the commutator has entries
$$
[C_1^{(\bm{\tau})},C_2^{(\bm{\tau})}]_{ij}	=(\mu_i-\mu_j)(C_2^{(\bm{\tau})})_{ij}.
$$
A $3\times3$ matrix with zero diagonal has zero determinant if its $(i,j)$ and $(j,i)$ entries both vanish for some $i\neq j$.
Thus a nonzero commutator determinant implies that $C_1^{(\bm{\tau})}$ has simple spectrum and every off-diagonal
entry of $C_2^{(\bm{\tau})}$ in its eigenbasis is nonzero.
	
Take $\rho_B=\id_3/3$ and $(X_1,X_2,X_3)=\varepsilon\bigl(M_2+M_6-M_7,\;0,\;-M_4+M_7\bigr).$
These operators define a positive-definite LMM state for sufficiently small nonzero $\varepsilon$. Direct calculation gives
$$
\bm{\tau}=\varepsilon^3(2,0,-2)^T,\qquad G\bm{\tau}=\varepsilon^5(16,0,-12)^T,
$$
and $\Delta_{\bm{\tau}}=64\varepsilon^{16},~
\det[C_1^{(\bm{\tau})},C_2^{(\bm{\tau})}]
=-2048i\varepsilon^{30}.$
Hence
$$
P=\Delta_{\bm{\tau}}\bigl|\det[C_1^{(\bm{\tau})},C_2^{(\bm{\tau})}]\bigr|^2
$$
is a nonzero real polynomial on $\mathcal X_{\mathrm{LMM}}$.
The argument of Proposition~\ref{prop:lmm-generic} shows that $\{P\ne0\}\cap\mathcal D_{\mathrm{LMM}}$ is dense in
$\mathcal D_{\mathrm{LMM}}$ and that its complement there has	Lebesgue measure zero in $\mathcal X_{\mathrm{LMM}}$.
Since this set is contained in $\mathcal U_{\bm{\tau}}$,	the latter is also dense and has full measure.
	
Finally, on the simple-spectrum locus, the ordered eigenvalues and spectral projectors $Q_i^{(\tau)}$ of $C_1^{(\bm{\tau})}$
vary continuously. The squared moduli of the off-diagonal entries	of $C_2^{(\bm{\tau})}$ are
$$
\operatorname{Tr}\!\left(	Q_i^{(\tau)}C_2^{(\bm{\tau})}	Q_j^{(\tau)}C_2^{(\bm{\tau})}\right),\qquad i\neq j.
$$
These quantities and $\Delta_{\bm{\tau}}$ are continuous on that locus, so $\mathcal U_{\bm{\tau}}$ is relatively open
in $\mathcal D_{\mathrm{LMM}}$.
\end{proof}

On $\mathcal U_{\bm{\tau}}$, we use the ordered eigenbasis of $C_1^{(\bm{\tau})}$ to define the spectral coordinates.
Let $\mu_1>\mu_2>\mu_3$ be its eigenvalues and
$Q_1^{(\tau)},Q_2^{(\tau)},Q_3^{(\tau)}$) the corresponding
spectral projectors. We use $C_2^{(\bm{\tau})}$ to fix the
remaining eigenvector phases and define
$$
\begin{aligned}
m_{1j}^{(\tau)}	&= \operatorname{Tr}\!\left(
	Q_1^{(\tau)} C_2^{(\bm{\tau})}
	Q_j^{(\tau)} C_2^{(\bm{\tau})}\right),
	\qquad j=2,3,\\
	h^{(\tau)}
&= \operatorname{Tr}\!\left(
	Q_1^{(\tau)} C_2^{(\bm{\tau})}
	Q_2^{(\tau)} C_2^{(\bm{\tau})}
	Q_3^{(\tau)} C_2^{(\bm{\tau})}\right).
\end{aligned}
$$

The compressed operators are traceless and satisfy
$\operatorname{Tr}(C_1^{(\bm{\tau})}C_3^{(\bm{\tau})})=0$.
Thus the first two diagonal entries of $C_2^{(\bm{\tau})}$
determine its third diagonal entry. Since the $\mu_i$ are
distinct, the first diagonal entry of $C_3^{(\bm{\tau})}$,
together with the two trace constraints on $C_3^{(\bm{\tau})}$,
determines its other two diagonal entries.

We define $\bm{\Phi}_{16}$ by collecting $\mu_1,\mu_2$, the
three diagonal coordinates
$$
\operatorname{Tr}(Q_1^{(\tau)}C_2^{(\bm{\tau})}),\qquad
\operatorname{Tr}(Q_2^{(\tau)}C_2^{(\bm{\tau})}),\qquad
\operatorname{Tr}(Q_1^{(\tau)}C_3^{(\bm{\tau})}),
$$
the quantities $m_{12}^{(\tau)},m_{13}^{(\tau)},h^{(\tau)}$,
the three complex traces
$$
\operatorname{Tr}\!\left(
Q_i^{(\tau)} C_3^{(\bm{\tau})}
Q_j^{(\tau)} C_2^{(\bm{\tau})}\right),
\qquad 1\leqslant i<j\leqslant3,
$$
and $s_{\bm{\tau}}$. Taking the real and imaginary parts of
the four complex coordinates gives $16$ real coordinates.

\begin{theorem}\label{thm:lmm}
For $\rho,\sigma\in\mathcal U_{\bm{\tau}}$, one has $\rho\sim_{\mathrm{LU}}\sigma$ if and only if $\bm{\Phi}_{16}(\rho)=\bm{\Phi}_{16}(\sigma)$.
\end{theorem}

The proof is outlined in Appendix~\ref{app:lmm}. By using the eigenbasis of $C_1^{(\bm{\tau})}$ in place of that of $\rho_B$, the theorem provides a finite LU criterion on the stated open set of LMM states.


\subsection{Obstruction and examples}

Each seed $\vv$ has a domain $\{\Delta_{\vv}>0\}$ on which Theorem~\ref{thm:compression} applies, and the domains of the seeds $\bm{v}^{(r)}$ differ. One may ask whether finitely many of them cover all full-rank states.
Proposition~\ref{prop:obstruction} shows that they do not.

\begin{proposition}
\label{prop:obstruction}
Suppose a one-parameter family of local unitaries $U_\theta\otimes V_\theta$ leaves $\rho$ unchanged, and the $U_\theta$ induce nontrivial rotations $R_\theta$ about a fixed axis $\bm{n}$ on the qubit. Then every equivariant map $\bm{v}$ satisfies $\Delta_{\bm{v}}(\rho)=0$.
\end{proposition}

\begin{proof}
Write $\bm{v}_0=\bm{v}(\rho)$. The local unitaries leave $\rho$ unchanged, while equivariance sends $\bm{v}_0$ to $R_\theta\bm{v}_0$. Hence
$$
R_\theta\bm{v}_0=\bm{v}_0
$$
for every $\theta$. The vectors fixed by all rotations about $\bm{n}$ are precisely the multiples of $\bm{n}$. Thus $\bm{v}_0=t\bm{n}$ for some real $t$.

Because $\rho$ is unchanged, its Gram matrix satisfies $R_\theta GR_\theta^T=G$, or equivalently $R_\theta G=GR_\theta$. Since $R_\theta\bm{n}=\bm{n}$, we also have
$$
R_\theta(G\bm{n})=G(R_\theta\bm{n})=G\bm{n}.
$$
Thus $G\bm{n}$ is fixed by every $R_\theta$ and must equal $g\bm{n}$ for some real $g$. It follows that $G\bm{v}_0=g\bm{v}_0$, so
$$
\bm{v}_0\times G\bm{v}_0=0\quad\text{and}\quad\Delta_{\bm{v}}(\rho)=0.
$$
This includes the case $\bm{v}_0=0$.
\end{proof}

Such full-rank states exist for every $d\geqslant2$. Let $H$ be a nonzero traceless Hermitian $d\times d$ matrix and define
$$
\rho_\varepsilon=\frac12\left(\id_2\otimes\frac{\id_d}{d}+\varepsilon\sigma_z\otimes H\right).
$$
For any nonzero real $\varepsilon$ satisfying \(|\varepsilon|\|H\|_{\mathrm{op}}<1/d\), this is a full-rank state with $X_3=\varepsilon H\neq0$. Set
$$
U_\theta=e^{-i\theta\sigma_z/2},\qquad V_\theta=\id_d.
$$
Since $U_\theta\sigma_zU_\theta^\dagger=\sigma_z$, the local unitary $U_\theta\otimes V_\theta$ leaves $\rho_\varepsilon$ unchanged for every $\theta$. Its action on the Bloch vector is a nontrivial rotation about the $z$ axis. The proposition therefore gives $\Delta_{\bm{v}}(\rho_\varepsilon)=0$ for every equivariant map $\bm{v}$. Thus, the union of these domains misses $\rho_\varepsilon$,
even though $\rho_\varepsilon$ is full rank.

We now revisit two known pairs of qubit–qutrit states that ordinary marginal words fail to distinguish. The first pair illustrates the obstruction in Proposition~\ref{prop:obstruction}. The second shows that the LU invariant
$s_{\bm{\tau}}=\|\bm{\tau}\|^2$ can distinguish states even when the Bloch-vector construction fails.

\begin{example}\label{ex:zx-lmm}
Consider the pair of states from Example~1 of Ref.~\cite{ZhangXie2026insufficient}. For sufficiently small nonzero real $\varepsilon$, let
\begin{equation}\label{eq:zx1}
\rho(H)=\frac{\id+\varepsilon H}{6},	\qquad		\rho(K)=\frac{\id+\varepsilon K}{6},		
\end{equation}
where $H=\sigma_z\otimes(\ket0\bra0-\ket2\bra2),K=|00\rangle\langle11|+|11\rangle\langle00|+|01\rangle\langle12|+|12\rangle\langle01|$.
\end{example}

Both states are LMM. The matrices $H$ and $K$ have the same spectrum, so the states have the same spectral moments $\operatorname{Tr}(\rho^k)$ and hence the same ordinary marginal words. The rotations $U_\theta=e^{-i\theta\sigma_z/2}$ stabilize $\rho(H)$ with $V_\theta=\id_3$ and stabilize $\rho(K)$ with $V_\theta=\diag(1,e^{-i\theta},e^{-2i\theta})$. Proposition~\ref{prop:obstruction} therefore gives $\Delta_{\vv}=0$ for every equivariant map on both states. In fact, $\tauv=0$ for both.

For $\rho(H)$, one has $\X=(0,0,\frac{\varepsilon}{3}\diag(1,0,-1))$ and $\rank G=1$. For $\rho(K)$, $G$ is proportional to the identity on the $(\bm{e}_1,\bm{e}_2)$ plane. The spectra of their Gram matrices are
\begin{equation}
	\spec G(\rho(H))=\frac{\varepsilon^2}{9}(0,0,2),~
	\spec G(\rho(K))=\frac{\varepsilon^2}{9}(0,1,1).
	\label{eq:specG}
\end{equation}
By Eq.~\eqref{eq:action}, $G\mapsto RGR^T$, so the spectrum of $G$ is LU invariant. The different spectra above therefore show that the two states are not LU equivalent. Thus, although ordinary marginal words do not distinguish the two states and Theorem~\ref{thm:compression} does not apply, the spectrum of $G$ distinguishes them.

\begin{example}\label{ex:zx-edgeless}
Consider the pair of globally unitarily equivalent but LU-inequivalent states from Example~2 of Ref.~\cite{ZhangXie2026insufficient}. In the ordered product basis	$\{|00\rangle,|01\rangle,|02\rangle,|10\rangle,|11\rangle,|12\rangle\}$,	they are given by
$$
\rho=\frac1{100}
	\begin{pmatrix}
		10&0&0&0&1&1\\
		0&12&0&1&0&1\\
		0&0&13&1&1&0\\
		0&1&1&14&0&0\\
		1&0&1&0&16&0\\
		1&1&0&0&0&35
\end{pmatrix},	\qquad	\rho'=W\rho W^\dagger,
$$
where $W=\operatorname{diag}(i,1,1,1,1,1)$.
\end{example}

Taking partial traces of the two states gives
\begin{eqnarray*}
\rho_A&=&
\begin{pmatrix}
	\operatorname{Tr}R_{00}&\operatorname{Tr}R_{01}\\
	\operatorname{Tr}R_{10}&\operatorname{Tr}R_{11}
\end{pmatrix}=\frac1{100}\operatorname{diag}(35,65),\\
\rho_B&=&R_{00}+R_{11}=\frac1{100}\operatorname{diag}(24,28,48).
\end{eqnarray*}
Thus both marginal spectra are simple. In the same product basis,
$R_{00}$ and $R_{11}$ are diagonal, so $\Gamma_\rho$ has no edges and
the connectivity condition of Theorem~\ref{thm:ordinary} is not
satisfied. Since $\rho$ and $\rho'$ have the same marginals and $W$ commutes with $\rho_A\otimes \id_3$ and $\id_2\otimes\rho_B$, all their ordinary marginal words agree. Nevertheless, this agreement does not imply LU equivalence.

For both states, $\rho_B$, $\av=(0,0,-0.3)^T$, and $X_3=R_{00}-R_{11}$ are the same.
Moreover, $X_3$ is diagonal, whereas $X_1=R_{01}+R_{10}$ and $X_2=i(R_{01}-R_{10})$ have zero diagonal. It follows that $G_{13}=G_{23}=0$ for each state.
Since $\av$ is proportional to $\bm{e}_3$, we have
$G\av=G_{33}\av$. Consequently, $\Delta_{\bm{a}}=0$
for both states, and Theorem~\ref{thm:separator} does not apply. Thus, although the trace-word family $\bm{\mathcal W}_3$, formed from $(\rho_B,a_3X_3,a_3\operatorname{Tr}(X_3^2)X_3,0)$, has the same values on both states, this agreement alone does not determine whether they are LU equivalent.

In contrast, the LU
invariant $s_{\bm{\tau}}$ distinguishes the two states:
$$
s_{\bm{\tau}}(\rho)-s_{\bm{\tau}}(\rho')=\frac{1}{976\,562\,500}\ne0.
$$
The LU invariant Gram determinant also distinguishes them:
$$
\det G(\rho)=0,\qquad \det G(\rho')=\frac{129}{3\,906\,250\,000}.
$$

\section{Operational Estimation}
\label{sec:operational}
Set $X_0=\rho_B$ and write $T_{i_1\cdots i_k}=\operatorname{Tr}(X_{i_1}\cdots X_{i_k})$. These primitive traces are measurable building blocks, although they are not individually LU invariant in general. The invariant families considered above are obtained from them in different ways.

Each ordinary marginal word $B_w$ is a polynomial in the $T_{i_1\cdots i_k}$. This follows by substituting $Y_0=\frac12\sum_{\mu=0}^{3}\sigma_\mu\otimes X_\mu,~Y_1=\tfrac12(\id_2+\sum_{i=1}^3T_i\sigma_i)\otimes \id_d,~Y_2=\sigma_0\otimes X_0$ into its defining trace, where $\sigma_0=\id_2$. Alternatively, a cycle test using the normalized operators
$Y_0,Y_1/d$, and $Y_2/2$ estimates
$B_w/(d^{n_1}2^{n_2})$, where $n_1$ and $n_2$ count the
occurrences of the letters $1$ and $2$ in $w$, respectively.
Multiplying the estimate by $d^{n_1}2^{n_2}$ recovers an estimate
of $B_w$.

For the Bloch construction, set $C_0=\rho_B$ and define
$\widehat F_{\bm a}=\diag(1,F_{\bm a})$, with rows and columns
indexed by $0,1,2,3$. Then
$C_r=\sum_{i=0}^{3}(\widehat F_{\bm a})_{ir}X_i$ for
$r=0,1,2,3$. Since the entries of $\widehat F_{\bm a}$
are polynomials in the primitive traces, every compressed
trace word in $\bm{\mathcal W}_3$ can be expressed as
\begin{equation}\label{eq:expand}
\begin{aligned}
\operatorname{Tr}(C_{r_1}\cdots C_{r_k})
={}&\sum_{i_1,\ldots,i_k=0}^{3}\left[\prod_{\ell=1}^{k}(\widehat F_{\bm a})_{i_\ell r_\ell}\right]T_{i_1\cdots i_k}.
\end{aligned}	
\end{equation}
On the LMM sector, $\tau_i=\sum_j\operatorname{Tr}(X_iX_jX_j)$. Consequently, $s_{\bm{\tau}}=\sum_{i=1}^3\tau_i^2$ and the trace words of $C_1^{(\bm{\tau})},C_2^{(\bm{\tau})},C_3^{(\bm{\tau})}$ are likewise polynomial expressions in the primitive traces.

The spectral coordinates $\bm{\Phi}_{24}$ and $\bm{\Phi}_{16}$ can be computed from these primitive traces, although they are generally not polynomial functions of them.

For $\bm{\Phi}_{24}$, let $p_m=\operatorname{Tr}(\rho_B^m)=T_{ 0\cdots0}$. Since $p_1=1$, the ordered eigenvalues $\beta_1>\beta_2>\beta_3$ of $\rho_B$ are the roots of
$$
x^3-x^2+\frac{1-p_2}{2}x-\frac{1-3p_2+2p_3}{6}=0.
$$
When the spectrum is simple, the corresponding projectors are
$$
Q_i^{(\rho_B)}=\prod_{j\neq i}\frac{\rho_B-\beta_j\id_3}{\beta_i-\beta_j}.
$$
Thus each $Q_i^{(\rho_B)}$ is a quadratic expression in $\rho_B$, with coefficients depending on the recovered eigenvalues. Substituting this expression and $C_r=\sum_i(F_{\bm{a}})_{ir}X_i$ into the definitions of $\bm{\Phi}_{24}$ expresses every coordinate in terms of primitive traces and the $\beta_i$.

For $\bm{\Phi}_{16}$, first compute $\tau_i=\sum_jT_{ijj}$ and $G_{ij}=T_{ij}$. Writing $C_1^{(\bm{\tau})}=\sum_i\tau_iX_i$, we obtain its power traces
$$
q_m:=\operatorname{Tr}[(C_1^{(\bm{\tau})})^m]
=\sum_{i_1,\ldots,i_m}
\tau_{i_1}\cdots\tau_{i_m}T_{i_1\cdots i_m},
\qquad m=2,3.
$$
On the LMM sector, $\operatorname{Tr}(C_1^{(\bm{\tau})})=0$. Hence the ordered eigenvalues $\mu_1>\mu_2>\mu_3$ of $C_1^{(\bm{\tau})}$ are the roots of
$x^3-\frac{q_2}{2}x-\frac{q_3}{3}=0$, and, when they are distinct, their projectors are
$$
Q_i^{(\bm{\tau})}=\prod_{j\ne i}\frac{C_1^{(\bm{\tau})}-\mu_j\id_3}{\mu_i-\mu_j}.
$$
The remaining compressed operators $C_r^{(\bm{\tau})}$ are linear combinations of the $X_i$, with coefficients determined by $\bm{\tau}$ and $G$. Substituting these operators and $Q_i^{(\bm{\tau})}$ into the formulas for $\bm{\Phi}_{16}$, together with $s_{\bm{\tau}}=\sum_i\tau_i^2$, expresses all its coordinates in terms of primitive traces and the $\mu_i$.

\begin{proposition}\label{prop:multicopy}
For $i_1,\dots,i_k\in\{0,1,2,3\}$,
\begin{equation}
  \operatorname{Tr}(X_{i_1}\cdots X_{i_k})
  =\operatorname{Tr}\!\Big[\big(\sigma_{i_1}\otimes\cdots\otimes\sigma_{i_k}\otimes P_{\mathrm{cyc}}\big)\,\rho^{\otimes k}\Big],
  \label{eq:multicopy}
\end{equation}
where the $\ell$th copy of $\rho$ occupies the registers $A_\ell B_\ell$, the Pauli string acts on $A_1\cdots A_k$, and $P_{\mathrm{cyc}}$ is the cyclic shift of $B_1\cdots B_k$.
\end{proposition}

\begin{proof}
	By Eq.~\eqref{eq:pauli}, $X_i=\operatorname{Tr}_A[(\sigma_i\otimes\id)\rho_{AB}]$ for $i=0,1,2,3$, where $X_0=\rho_B$ uses $\sigma_0=\id$ and $\operatorname{Tr}\sigma_i\sigma_j=2\delta_{ij}$.
	Taking tensor products over the copies,
	\begin{equation*}
		X_{i_1}\otimes\cdots\otimes X_{i_k}=\operatorname{Tr}_{A_1\cdots A_k}\!\Big[\big(\sigma_{i_1}\otimes\cdots\otimes\sigma_{i_k}\otimes\id_{B_1\cdots B_k}\big)\rho^{\otimes k}\Big].
	\end{equation*}
The cyclic shift satisfies $\operatorname{Tr}[(M_1\otimes\cdots\otimes M_k)P_{\mathrm{cyc}}]=\operatorname{Tr}(M_1\cdots M_k)$ for $d\times d$ matrices $M_\ell$, with $P_{\mathrm{cyc}}\ket{j_1,\dots,j_k}=\ket{j_2,\dots,j_k,j_1}$.
Multiplying by $P_{\mathrm{cyc}}$ and taking the trace over $B_1\cdots B_k$ gives Eq.~\eqref{eq:multicopy}.
\end{proof}

\begin{figure}[t]
  \centering
  \includegraphics{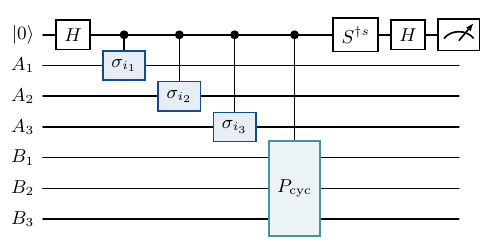}
  \caption{Hadamard test for $\operatorname{Tr}(X_{i_1}X_{i_2}X_{i_3})$.
  Three copies of $\rho$ are prepared on $(A_\ell,B_\ell)$, $\ell=1,2,3$.
  Controlled Pauli operators act on the qubit registers (blue) and a controlled cyclic shift acts on the qutrit registers (teal). Here $S=\operatorname{diag}(1,i)$ is the phase gate. With the ancilla measured in the computational basis, $\langle Z\rangle=\operatorname{Re}\operatorname{Tr}(X_{i_1}X_{i_2}X_{i_3})$ for $s=0$ and $\langle Z\rangle=\operatorname{Im}\operatorname{Tr}(X_{i_1}X_{i_2}X_{i_3})$ for $s=1$.}
  \label{fig:circuit}
\end{figure}

The operator in Eq.~\eqref{eq:multicopy} is unitary, so its expectation value can be measured by a Hadamard test, as shown in Fig.~\ref{fig:circuit}. The choices $s=0$ and $s=1$ yield the real and imaginary parts of this expectation value, respectively. Our circuit adds controlled Pauli operations on the qubit registers to the standard cycle test for multivariate traces~\cite{EkertEtAl2002direct,OszmaniecBrodGalvao2024}.

\section{Conclusion}\label{sec:conclusion}

Ordinary marginal words do not separate all LU orbits of qubit-qudit states. However, finitely many such words suffice when both marginal spectra are simple and the coherence graph is connected. The algebra generated by these words and the full LU-invariant ring have the same fraction field. Thus every polynomial LU invariant is a rational function of ordinary marginal words.

Covariant compression reduces LU equivalence to simultaneous unitary similarity on the qudit, together with a scalar condition. For qubit–qutrit states, this yields a criterion based on 24 real invariants on the stated charts. For locally maximally mixed qubit–qutrit states, a cubic equivariant vector yields a separate criterion based on 16 real invariants on a specified open subset. Certain continuous local symmetries obstruct this compression for every choice of equivariant vector.

When the marginal spectra are simple but the coherence graph is disconnected, the phase-locking argument fixes the relative qubit phase within each connected component, but not across components. The qubit marginal constrains the remaining phases. The open problem is to determine when these constraints force all states with the same ordinary marginal words to belong to a single LU orbit. Such a characterization would extend the ordinary-word criterion beyond the connected case.

\begin{acknowledgments}
	The authors used ChatGPT (OpenAI, GPT-6.3) to assist
	with checking selected mathematical derivations, constructing
	and checking illustrative matrix examples, and editing the
	manuscript. The authors directed its use, independently
	verified the derivations and calculations retained in the
	manuscript, and take full responsibility for its scientific
	content.
\end{acknowledgments}

\section*{Data availability}
No data were generated or analyzed in this study.

\appendix

\section{Proof of Proposition~\ref{prop:ordinary-generic}}\label{sb1}
\begin{proof}

Let $\rho_{AB}\in\mathcal D(\mathbb C^2\otimes\mathbb C^d)$. If $\lambda_0,\lambda_1$ and $\mu_1,\ldots,\mu_d$ are the eigenvalues of $\rho_A$ and $\rho_B$, respectively, define
$$
\Delta_A(\rho)=(\lambda_0-\lambda_1)^2,	\qquad	\Delta_B(\rho)=\prod_{j<k}(\mu_j-\mu_k)^2.
$$
Both discriminants are real polynomial functions of the entries of $\rho$. Taking a product state $\rho_A\otimes\rho_B$ whose marginals both have simple spectra, we obtain $\Delta_A\Delta_B\neq0$. Thus, $\Delta_A\Delta_B$ is not identically zero, and its zero set has measure zero in the affine space of trace-one Hermitian matrices. Consequently, almost all quantum states have marginals with simple spectra.
	
To establish the full-measure claim, it remains to show that the coherence graph is connected almost everywhere among states with simple marginal spectra. Define
$$
\kappa(\rho)=\sum_T\prod_{\{j,k\}\in E(T)}\omega_{jk}(\rho),
$$
where the sum runs over all spanning trees $T$ on $\{1,\ldots,d\}$. Since every edge weight is nonnegative, $\kappa(\rho)>0$ exactly when $\Gamma_\rho$ contains a spanning tree. Thus
$$
\kappa(\rho)>0	\quad\Longleftrightarrow\quad	\Gamma_\rho\text{ is connected}.
$$
	
For simple marginal spectra, the spectral projectors satisfy
$$
P_0=\frac{\rho_A-\lambda_1\id_A}{\lambda_0-\lambda_1},	\qquad	Q_j=\prod_{\ell\ne j}
	\frac{\rho_B-\mu_\ell \id_B}{\mu_j-\mu_\ell}.
$$
Substituting these expressions into
$$
\omega_{jk}(\rho)	=\operatorname{Tr}\!\left[(P_0\otimes Q_j)\rho(P_0\otimes Q_k)\rho\right]
$$
expresses $\kappa$ as a rational function of the matrix entries and marginal eigenvalues, with denominators consisting only of eigenvalue differences. Hence multiplication by $(\Delta_A\Delta_B)^N$, for a sufficiently large positive integer $N$, clears all denominators.
	
Let $H(\rho;\bm{\lambda},\bm{\mu})$ be the polynomial
obtained after clearing the denominators, with
$\bm{\lambda}=(\lambda_0,\lambda_1)$ and
$\bm{\mu}=(\mu_1,\ldots,\mu_d)$ treated as formal variables.
Define
$$
H_{\mathrm{sym}}(\rho;\bm{\lambda},\bm{\mu})=\frac{1}{2!\,d!}
\sum_{\pi\in S_2}\sum_{\eta\in S_d}
H(\rho;\pi\bm{\lambda},\eta\bm{\mu}).
$$
When the variables are evaluated at the simple marginal spectra
of $\rho$, every summand equals
$(\Delta_A(\rho)\Delta_B(\rho))^N\kappa(\rho)$.
Indeed, permuting the qudit eigenvalues only relabels the vertices,
while swapping the qubit eigenvalues exchanges $R_{00}$ and
$R_{11}$. Their off-diagonal entries satisfy
$(R_{11})_{jk}=-(R_{00})_{jk}$ for $j\neq k$, so the edge weights
are unchanged.

By construction, $H_{\mathrm{sym}}$ is separately symmetric
in $\bm{\lambda}$ and $\bm{\mu}$. By the fundamental theorem
of symmetric polynomials, it can be written as a polynomial
in the entries of \(\rho\) and the elementary symmetric
polynomials in the two sets of variables. Substituting the
corresponding signed coefficients of the marginal characteristic
polynomials gives a polynomial $F_p(\rho)$ satisfying
$$
F_p(\rho)=(\Delta_A(\rho)\Delta_B(\rho))^N\kappa(\rho)
$$
whenever both marginal spectra are simple.

	
To see that $F_p$ is not identically zero, take positive definite diagonal density matrices
$$
\tau_A=\operatorname{diag}(a_0,a_1),\qquad \tau_B=\operatorname{diag}(b_1,\ldots,b_d)
$$
with simple spectra, and a Hermitian matrix $K_B$ with zero diagonal and all off-diagonal entries nonzero. For sufficiently small nonzero real $t$,
$$
\rho_t=\tau_A\otimes \tau_B+t\,\operatorname{diag}(1,-1)\otimes K_B
$$
is positive definite and has marginals $\tau_A$ and $\tau_B$. Its upper diagonal block is $R_{00}(\rho_t)=a_0\tau_B+tK_B$, with
$$
(R_{00}(\rho_t))_{jk}=t(K_B)_{jk}\ne0\qquad(j\neq k).
$$
Thus its coherence graph is complete and hence connected, so $F_p(\rho_t)>0$.
	
Set $P=(\Delta_A\Delta_B)F_p$. The state $\rho_t$ satisfies $P(\rho_t)>0$, so $P$ is a nonzero polynomial on the real affine space of trace-one Hermitian matrices. Since $F_p=(\Delta_A\Delta_B)^N\kappa$ whenever both marginal spectra are simple, the set of states with simple marginal spectra and connected coherence graph is precisely
$$
\mathcal G=\{\rho\in\mathrm D(\mathbb C^2\otimes \mathbb C^d):P(\rho)\neq0\}.
$$
By Lemma 2.2 of Ref. \cite{PinedaMontoya2026}, the zero set of $P$ is closed and has Lebesgue measure zero, and its complement is dense in the ambient affine space. Hence $\mathcal G$ is relatively open and of full measure in $\mathrm D(\mathbb C^2\otimes \mathbb C^d)$. Moreover, the positive-definite states form an open subset of the ambient affine space and are dense in $\mathrm D(\mathbb C^2\otimes \mathbb C^d)$. It follows that $\mathcal G$ is also dense in $\mathrm D(\mathbb C^2\otimes \mathbb C^d)$.
\end{proof}

\section{Proof of Theorem~\ref{thm:birational}}
\label{app:birational}

To apply invariant-theoretic results over $\C$, we work
on the complex affine space
$$
\mathcal V
=\{Z\in M_{2d}(\C):\operatorname{Tr} Z=1\}.
$$
Let $\mathrm{L}
=\mathrm{GL}_2(\C)\times\mathrm{GL}_d(\C)$
act on $\mathcal V$ by local conjugation,
$$
(g,h)\cdot Z =(g\otimes h)Z(g\otimes h)^{-1}.
$$
We write $\C[\mathcal V]^{\mathrm{L}}$ and
$\C(\mathcal V)^{\mathrm{L}}$ for the ring of polynomial
invariants and the field of rational invariants of this
action, respectively.

As discussed in Sec.~2 of
Ref.~\cite{XieZhang2026twoqubit}, for two-qubit systems,
local unitary conjugation and local conjugation by
invertible complex matrices have the same ring of
complex polynomial invariants on the full complex
operator space $M_4(\C)$.
The same Zariski-density argument applies to the
complex operator space $M_{2d}(\C)$ of a qubit--qudit
system.

Although $\mathcal V$ is an affine space, it can be
identified with the vector space
$$
\mathcal V_0
=\{Z\in M_{2d}(\C):\operatorname{Tr} Z=0\}
$$
through the translation $Z\longmapsto Z-\frac{\id_{2d}}{2d}.$
This identification is equivariant under local
conjugation because
$$
\begin{aligned}
	&(g\otimes h)
	\left(Z-\frac{\id_{2d}}{2d}\right)
	(g\otimes h)^{-1}\\
	&\qquad
	=(g\otimes h)Z(g\otimes h)^{-1}
	-\frac{\id_{2d}}{2d}.
\end{aligned}
$$
Since $\mathrm{U}(2)\times \mathrm{U}(d)$ is Zariski dense in
$\mathrm{L}$, the two groups have the same ring of
polynomial invariants on $\mathcal V_0$.
Through the above identification, the same equality
holds on $\mathcal V$.

As explained in Sec.~2 of
Ref.~\cite{XieZhang2026twoqubit}, the complex matrix
space is the complexification of the real vector space
of Hermitian matrices.
In particular, a real basis of the traceless Hermitian
matrices is also a complex basis of $\mathcal V_0$.
Thus every complex-valued polynomial function on the
trace-one Hermitian matrices extends uniquely to a
polynomial function on $\mathcal V$ by allowing the
corresponding real coordinates to take complex values.
By uniqueness, this extension preserves invariance
under local unitary conjugation.
Combining the extension with the invariant-ring
equality established above, we obtain
$$
\Rfull
\cong\C[\mathcal V]^{\mathrm{U}(2)\times \mathrm{U}(d)}
=\C[\mathcal V]^{\mathrm{L}}.
$$

For $Z\in\mathcal V$, write $Z_A=\operatorname{Tr}_B Z,\qquad Z_B=\operatorname{Tr}_A Z.$
We retain the definitions of the canonical triple
$$
\bm{Y}(Z)
=\bigl(Y_0(Z),Y_1(Z),Y_2(Z)\bigr),
$$
where $Y_0(Z)=Z,	Y_1(Z)=Z_A\otimes\id_d,	Y_2(Z)=\id_2\otimes Z_B,$ and of the ordinary marginal words $
B_w(Z)=\operatorname{Tr} w(\bm{Y}(Z)).$

Polynomial extension preserves sums and products.
Hence every polynomial expression in the original
marginal words extends to the same expression in the
extended words.
Conversely, restriction to the trace-one Hermitian
matrices recovers the original expression.
We therefore identify $\Bord$ with the algebra
generated by the extended marginal words on
$\mathcal V$ and retain the same notation under
this identification.

By Lemma~\ref{lem:lengthbound}, every trace word
in three $2d\times 2d$ matrices is a polynomial
in trace words of length at most $N(2d)$.
Applying this result to the canonical triple
$\bm{Y}(Z)$, we may choose finitely many ordinary
marginal words $b_1,\ldots,b_m$ such that
$$
\Bord=\C[b_1,\ldots,b_m],
\quad
\Frac\Bord=\C(b_1,\ldots,b_m).
$$

We next construct a nonempty Zariski-open subset
of $\mathcal V$ on which the ordinary marginal
words separate $\mathrm{L}$-orbits.

Whenever $Z_A$ and $Z_B$ have simple spectra,
choose eigenbases $\{\bm{u}_0,\bm{u}_1\}$ and
$\{\bm{v}_1,\ldots,\bm{v}_d\}$ of $Z_A$ and $Z_B$,
respectively.
These bases need not be orthonormal, since $Z_A$
and $Z_B$ need not be Hermitian.
Set $\bm{e}_{aj}=\bm{u}_a\otimes \bm{v}_j,
~ a=0,1,~ j=1,\ldots,d.$
In this product basis, write $Z$ as a block matrix
with blocks
$$
Z_{ab}=(Z_{ab,jk})_{j,k=1}^{d},
~ a,b\in\{0,1\}.
$$
Thus $Z_{ab,jk}$ is the matrix entry with row
index $(a,j)$ and column index $(b,k)$.

Let $\Delta_A(Z)$ and $\Delta_B(Z)$ denote the
discriminants of the characteristic polynomials
of $Z_A$ and $Z_B$, respectively.
Define
\begin{multline*}
	\mathcal V^\circ
	:=\{Z\in\mathcal V:
	\Delta_A(Z)\Delta_B(Z)\ne0,\\
	Z_{ab,jk}\ne0
	\text{ for all }a,b,\ j\ne k\}.
\end{multline*}
The nonvanishing conditions are unaffected by
rescaling or relabelling the marginal eigenvectors.

\begin{lemma}\label{lem:generic-complex}
	The set $\mathcal V^\circ$ is a nonempty
	$\mathrm{L}$-invariant Zariski-open subset
	of $\mathcal V$.
\end{lemma}

\begin{proof}
	\textbf{1. $\mathrm{L}$-invariance.}
	Let $Z\in\mathcal V^\circ$ and $(g,h)\in\mathrm{L}$.
	Set
	$$
	Z'=(g\otimes h)Z(g\otimes h)^{-1}.
	$$
	By covariance of the partial traces, $
	Z'_A=gZ_Ag^{-1},~
	Z'_B=hZ_Bh^{-1}.$
	Hence the marginal spectra are unchanged.
	If $\{\bm{u}_a\}$ and $\{\bm{v}_j\}$ are eigenbases of
	$Z_A$ and $Z_B$, respectively, then $\{g\bm{u}_a\}$
	and $\{h\bm{v}_j\}$ are eigenbases of $Z'_A$ and $Z'_B$.
	The matrix of $Z'$ in the product basis
	$\{g\bm{u}_a\otimes h\bm{v}_j\}$ coincides with that of $Z$
	in the product basis $\{\bm{u}_a\otimes \bm{v}_j\}$.
	Thus all the required nonvanishing conditions
	are preserved, and $	\mathrm{L}\cdot\mathcal V^\circ=\mathcal V^\circ.$
	
	\textbf{2. Zariski openness.}
	We use the same denominator-clearing and symmetry
	argument as in the proof of
	Proposition~\ref{prop:ordinary-generic}.
	
	Suppose that both marginal spectra are simple.
	Let $\lambda_0,\lambda_1$ and
	$\mu_1,\ldots,\mu_d$ be the eigenvalues of
	$Z_A$ and $Z_B$, respectively.
	Define the spectral projectors
	$$
	P_a=\prod_{b\ne a}
	\frac{Z_A-\lambda_b\id_2}{\lambda_a-\lambda_b},
	$$
	and
	$$
	Q_j=\prod_{\ell\ne j}
	\frac{Z_B-\mu_\ell\id_d}{\mu_j-\mu_\ell}.
	$$
	These projectors need not be Hermitian.
	Set $E_{aj}=P_a\otimes Q_j$ and define
	$$
	\Psi(Z)
	=\prod_{a,b\in\{0,1\}}
	\prod_{j\ne k}
	\operatorname{Tr}(E_{aj}ZE_{bk}Z).
	$$
	In the product eigenbasis introduced above,
	$$
	\operatorname{Tr}(E_{aj}ZE_{bk}Z)
	=Z_{ab,jk}Z_{ba,kj}.
	$$
	Since the product runs over all $a,b\in\{0,1\}$
	and all ordered pairs $j\ne k$, we have
	$$
	\begin{aligned}
		\Psi(Z)\ne0
		\quad\Longleftrightarrow\quad&
		Z_{ab,jk}\ne0\\
		&\text{for all }a,b,\ j\ne k.
	\end{aligned}
	$$
	
The spectral projector formulas express $\Psi(Z)$ 	as a rational function of the entries of $Z$ 	and the marginal eigenvalues, with denominators
consisting only of eigenvalue differences.
Thus, for a sufficiently large positive integer $N$,
multiplication by
$(\Delta_A(Z)\Delta_B(Z))^N$
clears all denominators.
	
Permuting the eigenvalues of $Z_A$ relabels $P_0,P_1$, while permuting those of $Z_B$ relabels the projectors $Q_j$.
Since the product defining $\Psi$ runs over all
$a,b$ and all ordered pairs $j\ne k$, either
permutation merely rearranges its factors.
The discriminants are also symmetric in their
respective eigenvalues.
Consequently, after clearing the denominators,
the resulting polynomial is symmetric separately
in the two sets of eigenvalues.
	
Applying the fundamental theorem of symmetric
polynomials successively to these two sets,
we obtain a polynomial in the entries of $Z$
and the coefficients of the characteristic
polynomials of $Z_A$ and $Z_B$.
These coefficients are themselves polynomial
functions of the entries of $Z$.
Hence there exists a polynomial $\widehat\Psi$
on $\mathcal V$ such that
$$
\widehat\Psi(Z)=(\Delta_A(Z)\Delta_B(Z))^N\Psi(Z)
$$
whenever both marginal spectra are simple.
It follows that
$$
\mathcal V^\circ	=\{Z\in\mathcal V:	\Delta_A(Z)\Delta_B(Z)\widehat\Psi(Z)\neq0\}.
$$
Therefore $\mathcal V^\circ$ is Zariski open in $\mathcal V$.
	
\textbf{3. Nonemptiness.}
Choose diagonal matrices $H_A\in M_2(\C)$ and
$H_B\in M_d(\C)$, each with trace one and simple
spectrum.
Let $K\in M_d(\C)$ be a Hermitian matrix whose
diagonal entries vanish and whose off-diagonal
entries are all nonzero.
Set
$$
	Z_t=H_A\otimes H_B+
	t\begin{pmatrix}
		1&1\\
		1&-1
	\end{pmatrix}\otimes K.
$$
Since both factors of the perturbation are
traceless, we have $\operatorname{Tr}_B Z_t=H_A,~
\operatorname{Tr}_A Z_t=H_B.$
In particular, $Z_t\in\mathcal V$.
For every nonzero $t$, $
(Z_t)_{ab,jk}=\pm tK_{jk}\neq0$
for all $a,b$ and $j\ne k$.
Hence $Z_t\in\mathcal V^\circ$, proving
nonemptiness.
\end{proof}

Since $\mathcal V$ is an irreducible affine
space, every nonempty Zariski-open subset
of $\mathcal V$ is Zariski dense.
In particular, $\mathcal V^\circ$ is Zariski
dense in $\mathcal V$.

\begin{lemma}	\label{lem:characters}
Let $Z,Z'\in\mathcal V^\circ$. If
$$
\operatorname{Tr} w(\bm{Y}(Z))	=\operatorname{Tr} w(\bm{Y}(Z'))
$$
for every word $w$, then there exists a single invertible matrix $S\in\mathrm{GL}_{2d}(\C)$
such that $Y_i(Z')=SY_i(Z)S^{-1}, i=0,1,2$.
\end{lemma}

\begin{proof}
A matrix triple $(Y_0,Y_1,Y_2)$ is called
irreducible if its only common invariant
subspaces are $\{0\}$ and $\C^{2d}$.
	
We first prove that $\bm{Y}(Z)$ is
irreducible.
Let $\{\bm{u}_0,\bm{u}_1\}$ and $\{\bm{v}_1,\ldots,\bm{v}_d\}$
be eigenbases of $Z_A$ and $Z_B$, respectively.
The vectors $\bm{e}_{aj}=\bm{u}_a\otimes \bm{v}_j$
form a basis of $\C^{2d}$ consisting of
common eigenvectors of $Y_1(Z)$ and $Y_2(Z)$.
	
Let $W\ne\{0\}$ be a common invariant subspace
of the three matrices.
Since both marginal spectra are simple,
each joint spectral projector $E_{aj}=P_a\otimes Q_j$ is a polynomial in $Y_1(Z)$ and $Y_2(Z)$.
Thus each $E_{aj}$ preserves $W$.
Moreover,
$$
E_{aj}\bm{e}_{bk}
	=\begin{cases}
		\bm{e}_{aj},&(a,j)=(b,k),\\
		0,&(a,j)\ne(b,k).
	\end{cases}
$$
	
Choose a nonzero vector $\bm{\xi}\in W$ and write $
\bm{\xi}=\sum_{a,j}\xi_{aj}\bm{e}_{aj}.$
At least one coefficient $\xi_{bk}$ is nonzero.
Since
$$
E_{bk}\bm{\xi}=\xi_{bk}\bm{e}_{bk}\in W,
$$
we obtain $\bm{e}_{bk}\in W$.
	
The subspace $W$ is invariant under both
$Y_0(Z)=Z$ and every $E_{aj}$.
Therefore, for each $a\in\{0,1\}$ and $j\ne k$,
$$
E_{aj}Z\bm{e}_{bk}=Z_{ab,jk}\bm{e}_{aj}\in W.
$$
By the definition of $\mathcal V^\circ$,
$Z_{ab,jk}\ne0$ whenever $j\ne k$.
Hence $\bm{e}_{aj}\in W$ for every $a$ and
every $j\ne k$.
	
To obtain the remaining basis vectors, choose 	$\ell\ne k$, which is possible because $d\geqslant2$.
We already have $\bm{e}_{0\ell}\in W$.
For each $a\in\{0,1\}$, $
E_{ak}Z\bm{e}_{0\ell}
=Z_{a0,k\ell}\bm{e}_{ak}\in W.$
Since $Z_{a0,k\ell}\ne0$, it follows that
$\bm{e}_{ak}\in W$.
	
Thus every basis vector belongs to $W$, and
consequently $W=\C^{2d}$.
This proves that $\bm{Y}(Z)$ is irreducible.
The same argument applies to $\bm{Y}(Z')$.
	
A matrix triple is called completely reducible
if every common invariant subspace has a common
invariant complementary subspace.
Since both triples are irreducible, they are
also completely reducible.
	
By hypothesis, the two triples have equal traces
for all corresponding words.
Applying Theorem~1 of Ref.~\cite{AlpinIkramov2003}, we obtain a single
invertible matrix $S\in\mathrm{GL}_{2d}(\C)$ such that $Y_i(Z')=SY_i(Z)S^{-1},\qquad i=0,1,2$.
\end{proof}

\begin{proof}[Proof of Theorem~\ref{thm:birational}]
Let $Z,Z'\in\mathcal V^\circ$ have equal
ordinary marginal words.
For every positive integer $r$, we have
$$
	\begin{aligned}
		\operatorname{Tr}(Y_1(Z)^r)&=d\,\operatorname{Tr}(Z_A^r),\\
		\operatorname{Tr}(Y_2(Z)^r)&=2\,\operatorname{Tr}(Z_B^r).
	\end{aligned}
$$
Equality of the corresponding marginal words therefore implies that $Z_A$ and $Z'_A$ have the same power traces, as do $Z_B$ and $Z'_B$.
By Newton's identities, the power traces determine the characteristic polynomial. Hence the corresponding marginal matrices
have the same spectra.
	
Since these spectra are simple, all four 	marginal matrices are diagonalizable. Thus there exist $g\in\mathrm{GL}_2(\C)$ and $h\in\mathrm{GL}_d(\C)$ such that
$$
gZ'_Ag^{-1}=Z_A,\qquad 	hZ'_Bh^{-1}=Z_B.
$$
Define $\widetilde Z'	=(g\otimes h)Z'(g\otimes h)^{-1}$.  By covariance of the partial traces, $\operatorname{Tr}_B\widetilde Z'=Z_A,~	\operatorname{Tr}_A\widetilde Z'=Z_B$.
	
Ordinary marginal words are invariant under local conjugation by invertible matrices, since all three members of the canonical
triple undergo the same similarity transformation.
Thus $Z$ and $\widetilde Z'$ still have equal
ordinary marginal words.
Moreover, Lemma~\ref{lem:generic-complex}
implies that $\widetilde Z'\in\mathcal V^\circ$.
	
Applying Lemma~\ref{lem:characters} to $Z$ and $\widetilde Z'$, we obtain an invertible matrix $S$ such that $Y_i(\widetilde Z')=SY_i(Z)S^{-1},
\qquad i=0,1,2$. Since the corresponding marginal matrices have been aligned,
$$
Y_1(\widetilde Z')=Y_1(Z),\qquad 	Y_2(\widetilde Z')=Y_2(Z).
$$
Hence $S$ commutes with both $Y_1(Z)$ and $Y_2(Z)$.
	
As both marginal spectra are simple, the joint eigenspaces of $Y_1(Z)$ and $Y_2(Z)$ are one-dimensional. Therefore, in the product eigenbasis
$\{\bm{e}_{aj}\}$ introduced above, $S\bm{e}_{aj}=s_{aj}\bm{e}_{aj},	~ s_{aj}\neq0$.
	
We now show that $S$ factors as a tensor product.
From $\widetilde Z'=SZS^{-1}$, we obtain
$$
(\widetilde Z'_{aa})_{jk}
=\frac{s_{aj}}{s_{ak}}(Z_{aa})_{jk}.
$$
In the chosen eigenbasis of $Z_B$, the matrix
$Z_B$ is diagonal.
Since $Z_B=Z_{00}+Z_{11}$, we have $
(Z_{00})_{jk}+(Z_{11})_{jk}=0~(j\ne k).$
Similarly, $\operatorname{Tr}_A\widetilde Z'=Z_B$ implies
that, for $j\ne k$,
$$
	\begin{aligned}
		0
		&=(\widetilde Z'_{00})_{jk}
		+(\widetilde Z'_{11})_{jk}\\
		&=\frac{s_{0j}}{s_{0k}}(Z_{00})_{jk}
		+\frac{s_{1j}}{s_{1k}}(Z_{11})_{jk}\\
		&=\left(
		\frac{s_{0j}}{s_{0k}}
		-\frac{s_{1j}}{s_{1k}}
		\right)(Z_{00})_{jk}.
	\end{aligned}
$$
By the definition of $\mathcal V^\circ$,
$(Z_{00})_{jk}\ne0$ whenever $j\ne k$.
Hence $\frac{s_{0j}}{s_{0k}}=\frac{s_{1j}}{s_{1k}},$
or equivalently, $	\frac{s_{1j}}{s_{0j}}=\frac{s_{1k}}{s_{0k}}.$
It follows that there exists a nonzero constant
$c$ such that
$$
s_{1j}=cs_{0j},	\qquad j=1,\ldots,d.
$$
	
Define invertible operators $S_A$ and $S_B$ by
$S_A\bm{u}_0=\bm{u}_0,~ S_A\bm{u}_1=c\bm{u}_1,$
and
$S_B\bm{v}_j=s_{0j}\bm{v}_j,~ j=1,\ldots,d$. Then
$$
(S_A\otimes S_B)\bm{e}_{aj}	=s_{aj}\bm{e}_{aj}=S\bm{e}_{aj}
$$
for every $a,j$.  Consequently, $S=S_A\otimes S_B$. Returning to the original matrix $Z'$, we obtain
$$
Z'=T Z T^{-1},
$$
where $T=(g^{-1}S_A)\otimes(h^{-1}S_B)$. Thus $Z$ and $Z'$ belong to the same $\mathrm{L}$-orbit.
This proves that ordinary marginal words separate the $\mathrm{L}$-orbits in $\mathcal V^\circ$.
	
We now consider the generators $b_1,\ldots,b_m$ introduced at the beginning of this appendix. If $b_i(Z)=b_i(Z')$ for every $i$, then all
ordinary marginal words agree, since each of
them is a polynomial in $b_1,\ldots,b_m$.
The preceding argument shows that any two such
matrices in $\mathcal V^\circ$ belong to the
same $\mathrm{L}$-orbit.
	
Therefore, $b_1,\ldots,b_m$ separate the
$\mathrm{L}$-orbits in $\mathcal V^\circ$,
which is a nonempty $\mathrm{L}$-invariant
Zariski-open subset of $\mathcal V$ by
Lemma~\ref{lem:generic-complex}.
	
By Lemma~2.1 of Ref.~\cite{PopovVinberg1994},
a finite family of rational invariants that
separates orbits in general position generates
the field of rational invariants.
It follows that
$$
\C(\mathcal V)^{\mathrm{L}}=\C(b_1,\ldots,b_m)=\Frac\Bord.
$$
	
Under the identification
$\Rfull=\C[\mathcal V]^{\mathrm{L}}$, we have
$\Bord\subseteq\Rfull$.
Since every quotient of invariant polynomials
is an invariant rational function, we obtain
$$
\begin{aligned}
\Frac\Bord
		&\subseteq\Frac\Rfull\\
		&\subseteq\C(\mathcal V)^{\mathrm{L}}\\
		&=\Frac\Bord.
\end{aligned}
$$
Consequently, $	\Frac\Bord=\Frac\Rfull.$
\end{proof}

\section{Proof of Corollary~\ref{cor:localization}}\label{coro:localization}

By Hilbert's finiteness theorem, the invariant ring
$\Rfull$ is finitely generated. Thus there exist
$r_1,\ldots,r_\ell\in\Rfull$ such that every
element of $\Rfull$ is a polynomial in
$r_1,\ldots,r_\ell$.
By Theorem~\ref{thm:birational}, each generator
can be written as
$$
r_i=\frac{p_i}{q_i},\qquad p_i,q_i\in\Bord,\quad q_i\not\equiv0.
$$
Set $D=\prod_{i=1}^{\ell}q_i$. Since $\Bord$ is a subalgebra of the polynomial
ring $\C[\mathcal V]$, it has no zero divisors
and is therefore an integral domain.
Hence $D\not\equiv0$. Thus all generators
can be written with the same denominator $D$ as
$$
r_i=\frac{a_i}{D},\qquad a_i=p_i\prod_{j\ne i}q_j\in\Bord.
$$

For any $r\in\Rfull$, there exists a polynomial $P$
such that $r=P(r_1,\ldots,r_\ell)$. If $P$ has total
degree $k$, then
$$
p:=D^kP\left(\frac{a_1}{D},\ldots,\frac{a_\ell}{D}\right)\in\Bord,
$$
since multiplication by $D^k$ clears all denominators.
Hence $r=p/D^k$, which implies that
$\Rfull\subseteq\Bord[D^{-1}]$.
Consequently,
$\Rfull[D^{-1}]\subseteq\Bord[D^{-1}]$.
The reverse inclusion follows from
$\Bord\subseteq\Rfull$. Therefore,
$$
\Bord[D^{-1}]=\Rfull[D^{-1}].
$$

Now let $D\in\Bord$ be any nonzero element satisfying
this localization equality. Suppose that $\rho$ and
$\rho'$ have identical ordinary marginal words but
are not LU equivalent. Every element of $\Bord$,
including $D$, takes the same value at these two
states. If their common value $D(\rho)=D(\rho')$
were nonzero, then for every $r\in\Rfull$, the
representation $r=p/D^k$ with $p\in\Bord$ would give
$$
r(\rho)=\frac{p(\rho)}{D(\rho)^k}=\frac{p(\rho')}{D(\rho')^k}=r(\rho').
$$
Since the local unitary group is compact, its
polynomial invariants separate its orbits on the
real affine space of trace-one Hermitian matrices.
It would follow that $\rho\LUeq\rho'$, a contradiction.
Therefore, $D(\rho)=D(\rho')=0$.

Finally, we prove that $D$ vanishes on all locally
maximally mixed (LMM) states for $d\geqslant3$. Let
$$
\mathcal L_d=
\left\{
Z=Z^\dagger:
\operatorname{Tr}_B Z=\frac{\id_2}{2},\quad
\operatorname{Tr}_A Z=\frac{\id_d}{d}
\right\}
$$
be the real affine space containing all qubit--qudit
LMM states. We denote the restrictions of the two
invariant algebras to $\mathcal L_d$ by
$$
\mathcal B_{\mathcal L_d}
=\Bord|_{\mathcal L_d},
\qquad
\mathcal R_{\mathcal L_d}
=\Rfull|_{\mathcal L_d}.
$$
Here, for any algebra $\mathcal A$ of polynomial
functions, $\mathcal A|_{\mathcal L_d}$ denotes
the algebra consisting of the restrictions
$f|_{\mathcal L_d}$ of all $f\in\mathcal A$
to $\mathcal L_d$.
Both restriction algebras are integral domains,
since they are subalgebras of the algebra of
complex-valued polynomial functions on
$\mathcal L_d$.

Elements $f_1,\ldots,f_s$ of a complex algebra
$\mathcal A$ are called algebraically independent
over $\C$ if there is no nonzero polynomial
$P\in\C[t_1,\ldots,t_s]$ such that
$P(f_1,\ldots,f_s)=0$.

For a finitely generated integral domain
$\mathcal A$ over $\C$, its transcendence degree
$\operatorname{trdeg}_{\C}\mathcal A$ is the
maximum number of algebraically independent
elements of $\mathcal A$ over $\C$.
It coincides with the transcendence degree
of its fraction field.

For every $Z\in\mathcal L_d$, the lifted marginals
are $Y_1(Z)=\id_{2d}/2$ and $Y_2(Z)=\id_{2d}/d$.
Hence every ordinary marginal word is a scalar
multiple of a spectral moment $\operatorname{Tr}(Z^j)$.
By the Cayley--Hamilton theorem and Newton's
identities, all spectral moments are polynomial
expressions in the first $2d$ moments.
Since $\operatorname{Tr} Z=1$, we obtain
$$
\operatorname{trdeg}_{\C}\mathcal B_{\mathcal L_d}\leqslant 2d-1.
$$

On the other hand, the real dimension of
$\mathcal L_d$ is $3(d^2-1)$, while the effective
local unitary group $\mathrm{PU}(2)\times
\mathrm{PU}(d)$ has dimension $d^2+2$.
By Proposition~3 in Appendix~C of
Ref.~\cite{ZhangXie2026insufficient},
$$
\begin{aligned}
\operatorname{trdeg}_{\C}\mathcal R_{\mathcal L_d}&\geqslant 3(d^2-1)-(d^2+2)\\
	&=2d^2-5.
\end{aligned}
$$
The same bound applies to $\mathcal L_d$ because
the set of LMM states contains an open neighborhood
of $\id_{2d}/(2d)$ in $\mathcal L_d$.
Thus a polynomial vanishes on all LMM states if
and only if it vanishes identically on $\mathcal L_d$.

For $d\geqslant3$, we have
$2d^2-5-(2d-1)=2(d-2)(d+1)>0$.
Consequently, $\operatorname{trdeg}_{\C}\mathcal B_{\mathcal L_d}<\operatorname{trdeg}_{\C}\mathcal R_{\mathcal L_d}$.

Suppose that $\delta:=D|_{\mathcal L_d}$ is not
identically zero. For every $r\in\Rfull$, the
localization equality implies that $D^kr=p$ for
some $p\in\Bord$ and some nonnegative integer $k$.
Restricting this identity to $\mathcal L_d$ gives
$$
\delta^k(r|_{\mathcal L_d})=p|_{\mathcal L_d}.
$$
Since $\delta\not\equiv0$, it follows that
$r|_{\mathcal L_d}\in\Frac\mathcal B_{\mathcal L_d}$.
Hence
$$
\mathcal B_{\mathcal L_d}\subseteq\mathcal R_{\mathcal L_d}\subseteq\Frac\mathcal B_{\mathcal L_d},
$$
which implies that
$$
\Frac\mathcal B_{\mathcal L_d}=\Frac\mathcal R_{\mathcal L_d}.
$$
The two restriction algebras must therefore have
the same transcendence degree, contradicting the
strict inequality established above.
Thus $D$ vanishes identically on $\mathcal L_d$
and, in particular, on all LMM states for $d\geqslant3$.

\section{Proof of Theorem~\ref{thm:fingerprint}}\label{app:proofs}

The ordered eigenvalues $\beta_1,\beta_2$ of $\rho_B$ are LU invariant. Every other entry of $\bm{\Phi}_{24}$ is a trace of products of the covariant operators $Q_i$ and $C_r$, or the real or imaginary part of such a trace. By Lemma~\ref{lem:covariance}, these are all LU invariant. This proves necessity.

We now prove sufficiency. For $\rho\in\mathcal U_1$, let $W_\rho$ be a unitary matrix whose columns are eigenvectors of $\rho_B$, ordered according to $\beta_1>\beta_2>\beta_3$, with their phases chosen so that
$$
(W_\rho^\dagger C_1W_\rho)_{1j}>0,
\qquad j=2,3.
$$
In this canonical basis, write $c_{ij}=(C_1)_{ij}$. Then
$$
c_{12},c_{13}>0,\qquad
c_{31}=\overline{c_{13}}=c_{13}.
$$
We show how to reconstruct $\rho_B,C_1,C_2,C_3$ in this basis from $\bm{\Phi}_{24}(\rho)$.

First, the eigenvalues of $\rho_B$ and $\operatorname{Tr}\rho_B=1$ give
$$
\rho_B=\operatorname{diag}(\beta_1,\beta_2,1-\beta_1-\beta_2).
$$
For $C_1$, the relations $m_{1j}=|c_{1j}|^2$ and $h=c_{12}c_{23}c_{31}$ yield
$$
\begin{gathered}
(C_1)_{ii}=d_{1,i},\quad c_{12}=\sqrt{m_{12}},\\
c_{13}=\sqrt{m_{13}},\quad
c_{23}=\frac{h}{\sqrt{m_{12}m_{13}}}.
\end{gathered}
$$
Thus, all matrix entries of $C_1$ are determined.

For $C_2$, using $\operatorname{Tr}C_2=\operatorname{Tr}C_1^2$, we obtain
$$
(C_2)_{ii}=d_{2,i}\quad(i=1,2),\quad
(C_2)_{33}=\operatorname{Tr}C_1^2-d_{2,1}-d_{2,2}.
$$
Its off-diagonal entries are determined by
$$
(C_2)_{1j}=\frac{z^{(2)}_{1j}}{c_{1j}}\quad(j=2,3),~(C_2)_{23}=\frac{y^{(2)}}{\sqrt{m_{12}m_{13}}}.
$$

For $C_3$, since $\operatorname{Tr}(C_3)=0$,
$$
(C_3)_{ii}=d_{3,i}\quad(i=1,2),\qquad (C_3)_{33}=-d_{3,1}-d_{3,2}.
$$
Moreover,
$$
(C_3)_{13}=\frac{z^{(3)}_{13}}{c_{13}},\qquad (C_3)_{23}=\frac{y^{(3)}}{\sqrt{m_{12}m_{13}}}.
$$
To determine the remaining entry $(C_3)_{12}$, we use $\operatorname{Tr}(C_1C_3)=0$. In the canonical basis,
$$
0=\sum_i d_{1,i}d_{3,i}
+2\operatorname{Re}\!\left[
z^{(3)}_{12}+z^{(3)}_{13}
+(C_3)_{23}\overline{c_{23}}
\right],
$$
where $(C_3)_{23}\overline{c_{23}}
=\frac{y^{(3)}\overline h}{m_{12}m_{13}}.$ Therefore,
$$
\operatorname{Re}z^{(3)}_{12}
=-\frac12\sum_i d_{1,i}d_{3,i}
-\operatorname{Re}z^{(3)}_{13}
-\frac{\operatorname{Re}\!\left(y^{(3)}\overline h\right)}
{m_{12}m_{13}}.
$$
Since $\operatorname{Im}z^{(3)}_{12}$ is included in $\bm{\Phi}_{24}$, the full value of $z^{(3)}_{12}$, and hence
$$
(C_3)_{12}=\frac{z^{(3)}_{12}}{c_{12}},
$$
is also determined. 

The remaining off-diagonal entries follow from Hermiticity. All denominators above are nonzero because $\rho\in\mathcal U_1$ implies $c_{12}c_{13}\neq0$. Thus, the tuple
$$
\bigl(W_\rho^\dagger \rho_B W_\rho,\,W_\rho^\dagger C_r(\rho)W_\rho\bigr),\qquad r=1,2,3,
$$
is determined by $\bm{\Phi}_{24}(\rho)$. 

Consequently, if $\rho,\sigma\in\mathcal U_1$ and $\bm{\Phi}_{24}(\rho)=\bm{\Phi}_{24}(\sigma)$, their tuples coincide in their respective canonical bases. Setting  $V=W_\sigma W_\rho^\dagger$ then gives
$$
\sigma_B=V\rho_B V^\dagger,\qquad C_r(\sigma)=VC_r(\rho)V^\dagger\quad(r=1,2,3).
$$
This is Eq.~\eqref{eq:simsim}. Theorem~\ref{thm:compression} therefore implies that
$\rho\sim_{\mathrm{LU}}\sigma.$

\section{Proof of Theorem~\ref{thm:lmm}}\label{app:lmm}

Necessity follows directly from the local unitary invariance of each component of $\bm{\Phi}_{16}$.

We now prove sufficiency. For brevity, write
$C_r=C_r^{(\bm{\tau})},~Q_i=Q_i^{(\bm\tau)},~m_{1j}=m_{1j}^{(\bm\tau)},~h=h^{(\bm\tau)},~ r=1,2,3.$ Since $C_1$ has a simple spectrum, order its eigenvalues as $\mu_1>\mu_2>\mu_3$, and choose the phases of the corresponding eigenvectors so that $(C_2)_{12}>0,~ (C_2)_{13}>0.$
This is possible because the theorem assumes that the off-diagonal entries of $C_2$ in this eigenbasis are nonzero.

In this canonical basis, $\bm{\Phi}_{16}$ uniquely determines $C_1,C_2,C_3$. First, since $\operatorname{Tr}C_1=0$,
$$
C_1=\operatorname{diag}(\mu_1,\mu_2,-\mu_1-\mu_2).
$$
Next, the first two diagonal entries of $C_2$ are included in $\bm{\Phi}_{16}$, and the third is determined by $\operatorname{Tr}C_2=0$. Write
$$
m_{1j}=|(C_2)_{1j}|^2,\qquad h=(C_2)_{12}(C_2)_{23}(C_2)_{31}.
$$
Then
$$
(C_2)_{12}=\sqrt{m_{12}},~(C_2)_{13}=\sqrt{m_{13}},~(C_2)_{23}=\frac{h}{\sqrt{m_{12}m_{13}}}.
$$
The remaining entries follow from Hermiticity, so $C_2$ is completely reconstructed.

The diagonal entries of $C_3$ satisfy $\operatorname{Tr}(C_3)=0$ and $\operatorname{Tr}(C_1C_3)=0.$ The vector of diagonal entries of $C_3$ is orthogonal to both $(1,1,1)$ and $(\mu_1,\mu_2,\mu_3)$. Since the eigenvalues are distinct, these two vectors are linearly independent. Their common orthogonal complement is therefore one-dimensional and is spanned by $(\mu_2-\mu_3,\ \mu_3-\mu_1,\ \mu_1-\mu_2).$ Hence, there exists $t\in\mathbb R$ such that
$$
\bigl((C_3)_{11},(C_3)_{22},(C_3)_{33}\bigr)
=t(\mu_2-\mu_3,\ \mu_3-\mu_1,\ \mu_1-\mu_2).
$$
Since $\mu_2\neq\mu_3$ and $(C_3)_{11}=\operatorname{Tr}(Q_1C_3)$ is included in $\bm{\Phi}_{16}$, the value of $t$ is uniquely determined by $\bm{\Phi}_{16}$. Substituting $t$ into the expression above then determines the remaining two diagonal entries of $C_3$.

For $1\leqslant i<j\leqslant3$, the identity
$$
\operatorname{Tr}(Q_iC_3Q_jC_2)=(C_3)_{ij}\overline{(C_2)_{ij}}
$$
gives
$$
(C_3)_{ij}=\frac{\operatorname{Tr}(Q_iC_3Q_jC_2)}{\overline{(C_2)_{ij}}}.
$$
The denominator is nonzero by assumption, and the remaining entries follow from Hermiticity. Thus, $C_3$ is also completely reconstructed.

Now, if $\bm{\Phi}_{16}(\rho)=\bm{\Phi}_{16}(\sigma)$, the two states have the same $s_{\bm{\tau}}$, and the reconstruction above yields the same canonical matrix triple. Since $\rho_B=\id_3/3$ for LMM states, Theorem~\ref{thm:compression} implies that $\rho\sim_{\mathrm{LU}}\sigma.$

\end{document}